\documentclass{article}
\usepackage[preprint,nonatbib]{neurips_2026}

\usepackage[utf8]{inputenc}
\usepackage[T1]{fontenc}
\usepackage{hyperref}
\usepackage{url}
\usepackage{booktabs}
\usepackage{amsmath,amssymb}
\usepackage{graphicx}
\usepackage{caption}
\usepackage{subcaption}
\usepackage{algorithm}
\usepackage{algpseudocode}
\usepackage{makecell}
\usepackage{needspace}
\usepackage{microtype}
\usepackage{xcolor}
\definecolor{citecolor}{HTML}{0071BC}
\definecolor{linkcolor}{HTML}{ED1C24}
\hypersetup{colorlinks, citecolor=citecolor, linkcolor=linkcolor, urlcolor=citecolor, breaklinks=true}

\graphicspath{{figures/}}

\title{Keyless Detection and Effective-Key Recovery\\in a Table-Based LLM Watermark}

\author{%
  Hongliang Liu\\
  Palo Alto Networks\\
  \texttt{honliu@paloaltonetworks.com}\\
  \And
  Yuhao Wu\\
  Palo Alto Networks\\
  \texttt{yuhwu@paloaltonetworks.com}\\
}

\begin{document}
\maketitle

\begin{abstract}
Language-model providers keep the watermark key secret to control detection, yet publish much watermarked text. We ask what the key protects in table-based SynthID-Text. Each watermark score depends on the text only through a public index, so published text carries the watermark in a histogram of these indices. We find that a keyless detector built from one configuration's published documents detects the watermark on new prompts. On unedited Qwen2.5-7B text, the detector separates watermarked from unwatermarked documents with an AUROC of 0.973. On new prompts, AUROC is equivalent for 16-bit and 64-bit seeds, so wider seeds do not stop this detection. The detector's thresholds need unwatermarked text of the same model and prompt distribution. For strong watermarks, an observer can name a document's configuration or abstain; among eight candidates, 99.1\% of its names for watermarked documents are correct. With a searchable table seed, we recover the effective key from the same histogram. With this key, an attacker forges the watermark offline. At a fixed 30\% of sentences rewritten, the attacker evades the provider's detector on 93.3\% of documents with judge-rated meaning preserved. The seed thus protects the scoring rule only when it lies outside every family that we can search. Providers should therefore assume that observers of published text can detect the watermark without the key, and watermark designs may need a key-dependent index.
\end{abstract}

\section{Introduction}
\label{sec:intro}

A text watermark lets a language-model provider mark generated text and detect it later~\cite{kirchenbauer2023}, and SynthID-Text~\cite{dathathri2024} is one such watermark. Its tournament sampling keeps, at each layer, the candidate token with the higher g-value. Hugging Face Transformers ships a table-based implementation, in which each g-value is one bit of a binary table~\cite{wolf2020,hfsynthid2024}. The secret key, called a configuration, contains the table seed and one key for each layer, and the detector uses it too. The launch post advises that the configuration ``should be stored securely and privately, otherwise your watermark may be replicable by others''~\cite{hfsynthid2024}. A provider can keep its configuration secret and still publish much text written under it, so we ask what key secrecy then protects.

\begin{figure}[t]
  \centering
  \includegraphics[width=\textwidth]{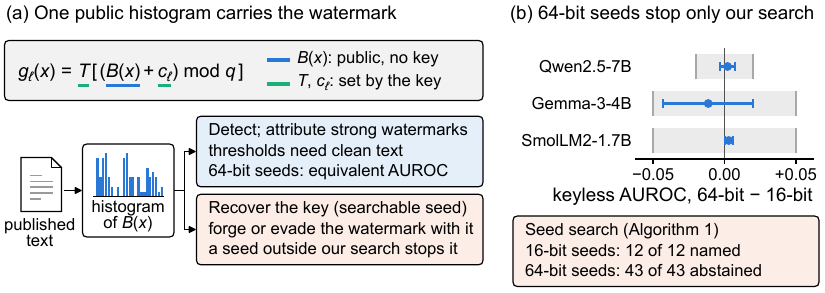}
  \caption{The key hides each watermark score, while the public base-index histogram reveals the watermark. (a)~Each layer reads its g-value at a public base index plus a secret offset, so the base-index histogram of published text carries the watermark. (b)~With 64-bit seeds, the seed search abstained on all 43 corpora, and keyless AUROC on new prompts was equivalent to that with 16-bit seeds. Dots: 64-bit minus 16-bit differences; error bars: 90\% intervals; gray: equivalence margins (Table~\ref{tab:keylessseed}).}
  \label{fig:overview}
\end{figure}

Every layer reads the table at a public base index of the n-gram, shifted by a secret offset (Figure~\ref{fig:overview}a). We derive this form from Bettucci's results~\cite{unsynth}: the base index uses no key, and the layer key sets only the offset. The offsets and the table seed thus form an effective key~\cite{basfuron2012}, the only secret that the scoring rule uses. N-grams with the same base index share their table entries under every key, so watermarked text favors some base indices. The key therefore hides each watermark score, while the base-index histogram of published text reveals the watermark (Section~\ref{sec:effectivekey}).

Earlier methods need the table or queries: Bettucci~\cite{unsynth} needs the table, and watermark stealing~\cite{jovanovic2024} needs queries to the watermarked model. Gloaguen et al.~\cite{gloaguen2025blackbox} and Wang et al.~\cite{ttpdetect} detect SynthID-Text without the key, and both query the provider's model. Aremu et al.~\cite{aremu2026} identify the source of unseen green-list text with a classifier trained on labeled outputs, and test SynthID-Text only with detector access. Our observer sends no query and uses published text, the public construction and, for thresholds, unwatermarked text of the same model (Appendix~\ref{app:related}).

We use this histogram in two ways. First, a keyless detector scores a text against the reference histogram of one configuration, and an attribution rule compares several such scores (Section~\ref{sec:keylesssec}). Second, the correlation of the histogram with the true table peaks at the secret offsets, and Bettucci~\cite{unsynth} uses these peaks when the table is known. We compute this correlation at every offset with a fast Fourier transform (FFT)~\cite{cooleytukey1965}, so a search over a seed family becomes practical. We call this search effective-key recovery (Sections~\ref{sec:fftrecovery} and~\ref{sec:recdocs}). With the recovered key, an attacker scores text as the provider's detector does and can forge the watermark or evade that detector offline (Section~\ref{sec:recscore}).

For example, an observer collects 150 published Qwen2.5-7B documents from one source and counts their base indices into a reference histogram. A new document from that source answers a prompt that no reference document used. The observer scores it against the histogram and flags it when the score exceeds a threshold set on unwatermarked Qwen2.5-7B text for the same prompts. On unedited Qwen2.5-7B text from new prompts, this keyless detector achieved an area under the receiver operating characteristic curve (AUROC) of 0.973 (Section~\ref{sec:keylessnew}). With a random hash of the same n-grams, the detector stayed near chance, so shared base indices carry the signal (Section~\ref{sec:keylesswhy}).

With the default seed 0 or a seed from an enumerable family, the search recovered the effective key (Section~\ref{sec:recdocs}). Bettucci~\cite{unsynth} concluded from the structure of the hash that the strength of the scheme rests on the table seed. An evasion counts as a joint success when a judge also rates the meaning as preserved. With a fixed 30\% of sentences rewritten, joint evasion success was 93.3\% for the attacker and 10.7\% for a blind control. Residual tests, which use evidence other than the mean score, caught most evasions that stopped just below the provider's threshold (Section~\ref{sec:residual}). An adaptive attacker evaded these tests on almost every document with judge-rated meaning preserved, after it rewrote nearly two thirds of the sentences (Table~\ref{tab:residual}).

We measured every result on the table-based implementation in Hugging Face Transformers and tested no production system. In these tests, only table seeds beyond every family that our search could enumerate kept the scoring rule secret. Wider seeds left keyless detection exposed: on new prompts, keyless AUROC with 64-bit seeds was equivalent to that with 16-bit seeds (Figure~\ref{fig:overview}b). We propose a key-dependent index as a design change for both uses, and we did not evaluate it (Section~\ref{sec:discussion} and Table~\ref{tab:design}). To show what the key protects, we build on Bettucci's collapse~\cite{unsynth} and make three contributions, in the order of Sections~\ref{sec:keylesssec} and~\ref{sec:recovery}.

\begin{itemize}
\item \textbf{Keyless detection and attribution.} With no key and no query, the observer detected the watermark on new prompts in three model families, also with 64-bit seeds (Section~\ref{sec:keylessnew}). Keyless power followed watermark strength (Section~\ref{sec:keylesslimits}). For strong watermarks, the attribution rule almost never named a wrong configuration, and it abstained where the evidence was weak (Section~\ref{sec:keylessattr}).
\item \textbf{Effective-key recovery.} An abstaining FFT search recovers the effective key when the table seed lies in a family that the observer can search (Sections~\ref{sec:fftrecovery} and~\ref{sec:recdocs}). In our tests, the search named no wrong seed and accepted no seed on an unwatermarked corpus.
\item \textbf{Watermark forgery and evasion.} With recovered offsets, the offline attacker achieved the same joint forgery success as with the true offsets (Section~\ref{sec:forgery}). At every tested edit budget, it evaded the provider's detector more often than a blind control (Section~\ref{sec:residual}).
\end{itemize}

\section{Background and method}
\label{sec:background}

\subsection{Table-based SynthID-Text}
\label{sec:construction}
\label{sec:threat}

At each of $m = 30$ layers, tournament sampling keeps the candidate token with the higher g-value~\cite{dathathri2024}. In the table-based implementation, the g-value of an n-gram $x$ at layer $\ell$ is $g_\ell(x) = T[\,H(x,k_\ell) \bmod q\,]$. Here $H$ is a public hash, $k_\ell$ a secret 63-bit layer key and $T$ a binary sampling table of size $q$. A table seed $s$ generates $T$. The defaults are $s = 0$ and $q = 2^{16}$, and the implementation accepts sizes up to $2^{24}$. One table seed with its 30 layer keys forms a configuration.

For a document $x$ with scored positions $P(x)$, the document score is
\begin{equation}
\bar{g}(x) \;=\; \frac{1}{|P(x)|}\sum_{i \in P(x)} \frac{1}{m}\sum_{\ell=1}^{m} g_\ell(x_i) ,
\label{eq:score}
\end{equation}
where $x_i$ is the n-gram that ends at position $i$. The provider's keyed detector, the mean-score detector, flags a document when $\bar g(x) > \tau$. The provider sets $\tau$ for each document length at a nominal 1\% false-positive rate on its own unwatermarked text.

An observer collects documents that one source published and assumes that they were all generated under one configuration. The observer knows the hash, the table size, the n-gram length and the layer count. The table seed and the layer keys stay secret, and the observer has no access to the detector and sends no queries. For thresholds, normalized scores and abstention, the observer also uses unwatermarked text of the same model, which it can generate for an open-weight model.

\subsection{The effective key}
\label{sec:effectivekey}
\label{sec:keyprotects}

Each g-value is read at a public base index plus a secret offset, a form that we derive from Bettucci's results~\cite[Sec.~3]{unsynth}. First, each layer key enters the hash in its last step, so all layers share the hash of the n-gram. Second, for a power-of-two $q$, the g-value depends on the 63-bit $k_\ell$ only through $k_\ell \bmod q$, 16 bits at the default size. The hash applies the recurrence $f(h,d) = (h + d)M + 1$, with a fixed odd multiplier $M$, so its last step expands to
\begin{equation}
\begin{aligned}
\mathrm{index}_\ell(x) &= \big(B(x) + c_\ell\big) \bmod q,\\
B(x) &= \big(H(x)M + 1\big) \bmod q, \qquad c_\ell = (k_\ell M) \bmod q .
\end{aligned}
\label{eq:collapse}
\end{equation}
The base index $B(x)$ depends on no key, and the effective offset $c_\ell$ carries the whole secret of layer $\ell$ (Figure~\ref{fig:overview}a). Equation~\eqref{eq:collapse} is exact for every power-of-two $q$, and Appendix~\ref{app:protocol} tests other sizes.

By equation~\eqref{eq:collapse}, each g-value in equation~\eqref{eq:score} equals $T[(B(x_i) + c_\ell) \bmod q]$. The scoring rule therefore uses only the offsets and the table seed, the effective key in the sense of Bas and Furon~\cite{basfuron2012}.

Two n-grams with the same base index receive the same g-value at every layer, under every key. We call each of the $q$ values of $B(x)$ an index entry, and this property the public grouping of n-grams by base index. The base-index histogram $h$ of a corpus counts its scored positions in each index entry. In watermarked text, some index entries occur more often, and $h$ records this excess. The key hides each watermark score, while the public histogram $h$ reveals the watermark.

Without the effective key, an observer cannot evaluate the scoring rule. With the default seed 0, the table is public, and with a seed from a restricted family, our search can find the table (Section~\ref{sec:fftrecovery}). Bettucci~\cite[Secs.~3 and~8]{unsynth} concluded that the scheme's strength rests on the table seed, and Section~\ref{sec:recovery} tests this conclusion for the scoring rule. The base index lies outside the effective key, so $h$ stays public under every key.

\paragraph{Prior analyses.} Dathathri et al.~\cite{dathathri2024} model one adversary, which steals the watermark from biases repeated across responses~\cite{jovanovic2024}, and their security parameter is the stored key length. By equation~\eqref{eq:collapse}, each layer carries at most $\log_2 q$ secret bits (16 by default); their seed-averaged collision-probability result stays valid after offset recovery. Bettucci~\cite{unsynth} derived the collapse and recovered the offsets of a known table; we extend recovery to a hidden seed and add keyless detection and attribution. Spoofing SynthID-Text from queries is harder than for comparable schemes and scrubbing easier~\cite{probing2024}; layer inflation~\cite{omidi2026}, paraphrase and back-translation~\cite{han2025synguard} remove or weaken it. Google runs SynthID detection as a portal that scans uploaded content, and it opened the portal first to early testers and a waitlist~\cite{kohli2025synthiddetector}. Appendix~\ref{app:related} reviews other keyless detectors, recovery and stealing attacks, and watermark schemes.

\subsection{FFT recovery of the effective key}
\label{sec:fftrecovery}
\label{sec:reading}

The correlation of $h$ with the sampling table peaks at the true offsets, and an FFT evaluates this correlation at every offset at once. For a known table, Bettucci~\cite[Sec.~3]{unsynth} scores each candidate key by its mean table entry over the $N$ scored positions of a corpus. Under equation~\eqref{eq:collapse}, this score depends on the corpus only through $h$. Each candidate key $k$ acts as an offset $c = kM \bmod q$ that shifts the table. We call this function of $c$ the offset evidence:
\begin{equation}
S(c) \;=\; \frac{1}{N}\sum_{v} h[v]\, T\big[(v + c) \bmod q\big] .
\label{eq:corr}
\end{equation}

At a true offset $c_\ell$, $S(c_\ell)$ equals the corpus mean g-value of layer $\ell$, which lies above the table mean in watermarked text. At any other offset, $S$ averages table entries that no layer read for these n-grams, so $S$ stays near the table mean. A single scan therefore recovers the offsets of all layers at once, as Bettucci observed, because $S$ carries no layer index.

\begin{figure}[t]
  \centering
  \includegraphics[width=\textwidth]{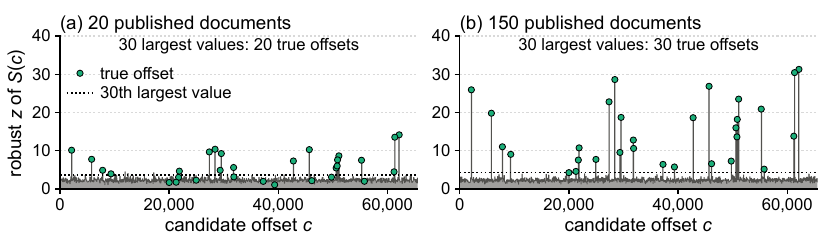}
  \caption{The offset evidence peaked at the true offsets, and with 150 documents every true offset exceeded all other offsets. Known-table $S(c)$ for the first 20 or 150 documents of one recovery-set configuration, as a robust $z$ over all 65{,}536 offsets. Values below 0 are drawn at 0. Dots: the 30 true offsets; dotted: the 30th largest value. Peaks fall with layer depth: at 20 documents, the 10 true offsets below the dotted line belong to layers 17 and 22 to 30.}
  \label{fig:spectrum}
\end{figure}

\begin{algorithm}[t]
\caption{Hidden-seed recovery}
\label{alg:recovery}
\begin{algorithmic}[1]
\Require observed corpus, public construction, declared seed family $\mathcal{F}$, layer
         count $m$, threshold $z^\ast = \max\big(6,\ \bar\Phi^{-1}(0.01/|\mathcal{F}|)\big)$
\State split the corpus by document into a discovery half $\mathcal{D}$ and a validation half $\mathcal{V}$
\State histogram the base indices of $\mathcal{D}$, $\mathcal{V}$ and the full corpus; transform each once
\For{each seed $s \in \mathcal{F}$}
  \State build $T_s$ and its transform
  \State $\mathcal{C}_s \gets$ the $m$ largest offsets of $S^{\mathcal{D}}_s$ \Comment{selected on $\mathcal{D}$, then frozen}
  \State $J(s) \gets \frac{1}{m}\sum_{c \in \mathcal{C}_s} S^{\mathcal{V}}_s(c) - \bar{T}_s$
         \Comment{scored on $\mathcal{V}$ only}
\EndFor
\State $\hat{s} \gets \arg\max_s J(s)$, ties to the lower index
\State $z \gets \big(J(\hat s) - \mathrm{med}_s J\big) / \big(1.4826\,\mathrm{MAD}_s J + 10^{-12}\big)$
\If{$z \le z^\ast$} \Return abstain \EndIf
\State \Return $\hat{s}$ and the $m$ largest offsets of $S_{\hat s}$ on the full corpus
\end{algorithmic}
\end{algorithm}

Equation~\eqref{eq:corr} is a circular cross-correlation of $h$ with $T$, which the discrete Fourier transform (DFT) evaluates at all $q$ offsets:
\begin{equation}
S \;=\; \frac{1}{N}\,\operatorname{DFT}^{-1}\!\Big(\overline{\operatorname{DFT}(h)} \odot \operatorname{DFT}(T)\Big) .
\label{eq:spectral}
\end{equation}
The identity is the textbook convolution theorem, and an FFT~\cite{cooleytukey1965} computes $S$ in $O(N + q\log q)$, compared with $O(qN)$ for a direct scan over positions. Collard et al.~\cite{collard2007} use the Walsh--Hadamard transform in the same way for XOR-keyed correlations in linear cryptanalysis. Appendix~\ref{app:cost} measures its speed (Table~\ref{tab:speedup}). For one known table, a direct scan finishes in seconds~\cite{unsynth}. When the scan repeats for each table of a seed family, the transform of $h$ is computed once, and each further table costs $O(q\log q)$.

With a known table, the offsets are the positions of the $m$ largest values of $S$, without their layer order. We call this known-table recovery, the setting of Bettucci~\cite{unsynth}. The table seed determines the whole table on a given device, so the observer can search an enumerable seed family for the hidden table. In hidden-seed recovery, the observer repeats the scan for each seed of a declared seed family $\mathcal{F}$ (Algorithm~\ref{alg:recovery}). Peak height falls with layer depth, so the search identifies the table from the strongest layers before it recovers the weakest offsets (Figure~\ref{fig:spectrum}).

The search abstains unless the best seed stands out from the family by a robust $z$ above $z^\ast$. In Algorithm~\ref{alg:recovery}, MAD is the median absolute deviation and $\bar\Phi$ the upper normal tail. The threshold $z^\ast$ equals 6 up to $2^{20}$ seeds, 6.08 at $2^{24}$ and 6.51 at $2^{28}$. We set the search rules before any search ran, except for the family-size term of $z^\ast$, which changes no reported decision (Appendix~\ref{app:searchrules}).

\section{Experimental setup}
\label{sec:setup}

We evaluate the table-based implementation in Hugging Face Transformers. Releases 4.46.0, the first with SynthID-Text~\cite{hfsynthid2024}, through 5.22.2 ship the same code. A comment in that code states that the Gemini App watermark uses different hashing, so we make no claim about Gemini. We draw a fresh table seed and 30 fresh layer keys for each configuration, and every seed family that we search is restricted.

We measure keyless detection and attribution on Qwen2.5-7B-Instruct~\cite{qwen2024}, Gemma-3-4B~\cite{gemma2025} and SmolLM2-1.7B~\cite{allal2025}. Their configurations have seeds of 16 to 64 bits and tables of $2^{16}$ to $2^{24}$ entries (Appendix~\ref{app:keyless}). We test other model sizes with Qwen2.5-1.5B, 3B and 14B. Tables have the default $2^{16}$ entries unless a result states another size.

Most documents come from a bank of 64 prompts, split into two halves. We build each reference histogram from documents of one half, except where a result states otherwise. We test the keyless detector on new prompts from the other half and on held-out documents of seen prompts from the same half. New prompts are prompts that no reference document used, and the thresholds for them come from unwatermarked text of the same prompts. We also use a separate pool of 20{,}000 diverse prompts from eight templates (Appendix~\ref{app:keylesssplits}).

Unwatermarked model text is text that the scored model generates without the watermark. The human text consists of 5{,}116 passages from three domains. The passages come from CNN/DailyMail~\cite{hermann2015,see2017} (1{,}000), WikiText-103~\cite{merity2016wikitext} (120 and 2{,}000, from separate articles) and OpenWebText~\cite{gokaslan2019openwebtext} (1{,}996).

The recovery set has five Qwen2.5-7B-Instruct configurations with 600 watermarked documents each and 800 unwatermarked documents as negatives. Two more configurations use 20-bit seeds, and we test transfer on three Gemma-3-4B configurations. The attack set has five other Qwen2.5-7B-Instruct configurations. For each, the provider publishes a recovery corpus (300 documents for the first, 200 for the others) and 30 further documents for evasion. We evaluate watermark forgery on 400 target--configuration pairs, with 40 human-written news passages and 40 model-written passages per configuration. The provider sets $\tau$ on 400 of 480 unwatermarked documents, and we hold out the other 80 (Table~\ref{tab:inventory}).

The attacks use candidate generators, a proxy model and a model judge of meaning and fluency. Unless stated otherwise, we score 240 tokens and report 95\% cluster-bootstrap intervals over configurations and documents in brackets. Appendix~\ref{app:protocol} names the models and lists the prompts, deduplication, calibration populations, reporting formats and counts.

\section{Keyless detection and attribution}
\label{sec:keylesssec}

Reference histograms of published text reveal the watermark, and for strong watermarks its configuration, on prompts that no reference document used (Section~\ref{sec:effectivekey}).
The observer scores each text against these histograms, and with these scores alone it ranks texts and chooses among configurations. For thresholds, normalized scores and abstention, it also uses unwatermarked text of the same model (Section~\ref{sec:threat}).

\subsection{Evidence from shared base indices}
\label{sec:keylessmech}

N-grams in one index entry share their g-values at every layer, under every key (Section~\ref{sec:effectivekey}). The base-index histogram of published text therefore records the watermark preference of each entry. That preference also applies to n-grams of the entry that no reference document contained, so the keyless detector transfers to new prompts.

To first order, the watermark multiplies the clean-text frequency $P_0(v)$ of index entry $v$ by the tilt
\begin{equation}
r(v) \;\approx\; 1 + 4\sum_{\ell=1}^{m}\delta_\ell\Big(T\big[(v + c_\ell) \bmod q\big] - \tfrac{1}{2}\Big).
\label{eq:tiltmain}
\end{equation}
The elevation $\delta_\ell$ of layer $\ell$ is the mean rise of its g-values above 0.5 in watermarked text. Watermarked text has the entry frequency $P_{\mathrm{wm}}(v) = P_0(v)\,r(v)$, which its histogram estimates without the effective key: no table, seed, offsets or FFT. The logarithm of $P_{\mathrm{wm}}(v)$ is the sum of a clean-text term, $\log P_0(v)$, and the watermark term $\log r(v)$. The clean-text term depends on the model and the prompts, so thresholds need unwatermarked text of the scored prompt distribution (Section~\ref{sec:keylesslimits}).

If the index entries are renumbered, every histogram score stays the same, so the signal lies in which n-grams share an entry. A random hash of the same n-gram puts n-grams with independent tilts into one bin, so only exact matches with reference n-grams carry signal there.

Table size sets the resolution of the histogram. A scored position shared its entry with 0.61 other reference n-grams on average at $q = 2^{16}$ and 150 reference documents, and with 0.0024 at $2^{24}$. A first-order model of this signal and its noise uses the tilt variance of the true tables and no measured AUROC (Appendix~\ref{app:keylesstheory}). The keyless detector itself never uses the true tables. The model predicted keyless AUROC with a median error below 0.03 in each of the three families, over 96 conditions (Figure~\ref{fig:keylesstheory}b). We set the Gemma, SmolLM2 and Qwen2.5-14B predictions before the measurements.

\subsection{Histogram scoring and attribution}
\label{sec:keyless}

The observer builds reference histograms from published documents and compares the base indices of a text with them. The reference histogram $h$ of one configuration counts the base indices of its reference documents, the published documents that the observer assigns to that configuration. From $h$, the observer computes the weight
\begin{equation}
w(v) \;=\; \log\!\big(q\,\hat{P}_{\mathrm{wm}}(v)\big), \qquad \hat{P}_{\mathrm{wm}}(v) = \frac{h[v] + 1}{\sum_{u} h[u] + q},
\label{eq:keyless}
\end{equation}
with add-one smoothing. The histogram score of a text is the mean of $w$ over its scored positions, a log-likelihood ratio against uniformly distributed index entries. The keyless detector flags a text when its histogram score exceeds a threshold set at a 1\% false-positive rate on unwatermarked model text. The threshold needs unwatermarked text of the same model, decoding settings and prompt distribution (Table~\ref{tab:thresholdsources}), which an observer of an open-weight model can generate.

For attribution, the observer builds one reference histogram for each candidate configuration $k$ and computes the histogram scores $s_k$ of a text. With equal priors, the top candidate by $s_k$ is the choice of multinomial naive Bayes on base-index counts with add-one smoothing. The observer normalizes each score to $z_k = (s_k - \mu_k)/\sigma_k$. The mean $\mu_k$ and standard deviation $\sigma_k$ of $s_k$ come from unwatermarked model text of the scored prompt distribution (479 Qwen2.5-7B documents; Table~\ref{tab:inventory}). The attribution rule ranks the candidates by $z_k$, and forced choice names the top-ranked candidate for every document.

In attribution with abstention, the observer names the top-ranked candidate only when its $z_k$ exceeds a joint threshold, and abstains otherwise. The joint threshold is the 99th percentile of the largest $z_k$ on unwatermarked model text, so it targets a false naming rate of 1\%. We report the correct attribution, misattribution and abstention rates over watermarked documents, and the conditional precision among named documents.

\subsection{Detection on new prompts}
\label{sec:keylessnew}

The keyless detector found the watermark on new prompts and rarely flagged human text. Each reference histogram comes from 150 documents of one half of the prompt bank, and the test uses the other half (new prompts; Section~\ref{sec:setup}). The main population is eight Qwen2.5-7B-Instruct configurations with $2^{16}$ tables. Negatives and thresholds are unwatermarked model text from the test half (Table~\ref{tab:inventory} in Appendix~\ref{app:keylesssplits}).

With 150 reference documents, the AUROC on new prompts was 0.973 [0.967, 0.979], and 0.904 with 40 (Figure~\ref{fig:keylesstable}a). On diverse prompts, one document per prompt, the detector with a bank reference histogram achieved 0.990 [0.988, 0.993]. This test had five 64-bit configurations, 1{,}982 watermarked and 472 unwatermarked documents. On excerpts of 100 tokens or fewer, the keyless detector flagged fewer watermarked excerpts than the keyed detector (Appendix~\ref{app:surrogate}).

We evaluated the keyless detector in three model families and four Qwen2.5 sizes, each family with its own reference histograms (Table~\ref{tab:jointattr}). Keyless power followed watermark strength (Section~\ref{sec:keylesslimits}). Reference histograms from 7B text transferred to Qwen2.5-1.5B and 3B text, which share the 7B tokenizer. A Qwen detector scored Gemma text at an AUROC of 0.50 (Appendix~\ref{app:keylesssplits}).

At their 1\% thresholds, the eight Qwen2.5-7B keyless detectors flagged 73.7\% of the watermarked new-prompt documents on average (Table~\ref{tab:thresholdsources}). Under the new-prompt protocol, no Qwen2.5-7B detector flagged more than 0.98\% of a human set (Table~\ref{tab:humanfp}). Under the seen-prompt protocol, no Qwen or Gemma detector flagged any of the 5{,}116 human passages, at any tested table size. On unwatermarked text of four other models, the mean false-positive rate stayed below the nominal 1\%. On held-out unwatermarked 7B text, one of the eight detectors flagged 3.6\%.

\subsection{Representation, seed width and table size}
\label{sec:keylesswhy}

Keyless power depended on the grouping by base index and on table size, and its AUROC on new prompts was equivalent across seed widths.

\paragraph{Representation.} Only the base index carried the watermark signal on new prompts, for every classifier that we tested (Table~\ref{tab:ablation}). On the base index, naive Bayes and logistic regression chose the right one of eight configurations for about 91\% of documents. With a random hash of the same 5-gram, both classifiers fell to chance, and the keyless AUROC was 0.507. BERT-Base, fine-tuned as in Aremu et al.~\cite{aremu2026}, chose correctly for 15\% (Appendix~\ref{app:keylessbase}). With up to 4{,}000 training documents per configuration, it reached at most 21\%. On seen prompts, the hashed n-gram statistics also detected the watermark, because they memorize n-grams of these prompts.

\begin{table}[t]
\centering\small
\caption{Only the SynthID base index gave strong discrimination on new prompts and on the new distribution, for every classifier that we tested. Qwen2.5-7B-Instruct, $2^{16}$ tables, 150 reference documents per configuration, 240 tokens. Detection AUROC: mean over eight configurations (new distribution: five, on diverse prompts); chance 0.5. Forced choice: accuracy among eight configurations; chance 12.5\%. $^\dagger$Same choices as naive Bayes. $^\ast$For detection, also trained on 150 unwatermarked documents. ---: not reported. Intervals: Table~\ref{tab:ablationci}.}
\label{tab:ablation}
\setlength{\tabcolsep}{4pt}
\begin{tabular}{@{}llcccc@{}}
\toprule
 & & \multicolumn{3}{c}{Detection AUROC} & Forced choice (\%) \\
\cmidrule(lr){3-5}\cmidrule(l){6-6}
Feature counted & Classifier & \makecell{Seen\\prompts} & \makecell{New\\prompts} & \makecell{New\\distribution} & \makecell{New\\prompts} \\
\midrule
\textbf{SynthID base index} & histogram score$^\dagger$ & 0.971 & \textbf{0.973} & \textbf{0.990} & \textbf{90.6} \\
                            & normalized score          & ---   & ---   & ---   & \textbf{91.0} \\
                            & logistic regression       & ---   & ---   & ---   & \textbf{91.2} \\
\addlinespace
Random hash of the 5-gram   & histogram score$^\dagger$ & 0.818 & 0.507 & 0.510 & 12.7 \\
                            & logistic regression       & ---   & ---   & ---   & 13.7 \\
\addlinespace
Hash of the 4 context tokens & histogram score          & 0.772 & 0.502 & 0.513 & --- \\
Token unigrams              & histogram score           & 0.518 & 0.497 & 0.508 & --- \\
\addlinespace
Hashed 1--3-grams$^\ast$    & naive Bayes               & 0.806 & 0.517 & 0.552 & 14.5 \\
                            & logistic regression       & 0.754 & 0.502 & 0.548 & 15.0 \\
\addlinespace
Text (WordPiece)            & BERT-Base, fine-tuned     & ---   & ---   & ---   & 15.0 \\
\bottomrule
\end{tabular}
\end{table}

\paragraph{Seed width.}
\label{sec:keylessseed}
With 64-bit seeds, the mean keyless AUROC on new prompts was equivalent to that with 16-bit seeds in all three families (Table~\ref{tab:keylessseed}). The seed search abstained on all 43 corpora with 64-bit seeds (Figure~\ref{fig:overview}b). These CUDA-built 64-bit seeds lay outside every family that we could search (Section~\ref{sec:discussion}).

\begin{figure}[t]
\centering
\includegraphics[width=\linewidth]{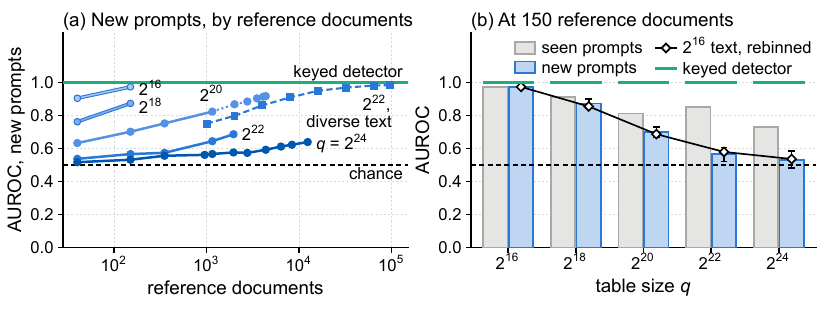}
{\phantomsubcaption\label{fig:keylesstable-a}}%
{\phantomsubcaption\label{fig:keylesstable-b}}%
\caption{With a larger table, the keyless detector needed more reference text, while keyed detection stayed near its ceiling. Keyless AUROC of Qwen2.5-7B-Instruct, 240 tokens, means over configurations; the largest reference histograms rest on one or two configurations. Green: the provider's keyed detector (AUROC 0.999 to 1.000). (a)~Dotted: later fits of one $2^{20}$ configuration. Squares: one $2^{22}$ configuration with diverse reference text. (b)~Error bars: 95\% intervals of new-prompt bars. Diamonds: $2^{16}$ text counted modulo $q$. Black dashed: chance.}
\label{fig:keylesstable}
\end{figure}

\paragraph{Table size.}
\label{sec:keylesstable}
Keyless power fell with table size, while keyed detection stayed near its ceiling (Figure~\ref{fig:keylesstable}; Table~\ref{tab:keylesstable}). With 150 reference documents from the prompt bank, the AUROC fell from 0.973 at $2^{16}$ to 0.532 at $2^{24}$ (Figure~\ref{fig:keylesstable}b). The base indices of the same $2^{16}$ text, counted modulo each larger $q$, reproduced this fall within 0.018 in AUROC. At $2^{24}$, this recount yielded 0.536, against 0.532 for text of a real $2^{24}$ table. At a fixed reference budget, the fall of this score thus comes from the resolution of the histogram.

More reference text restored part of the keyless power (Figure~\ref{fig:keylesstable}a; Appendices~\ref{app:keylesssize} and~\ref{app:keylesslaw}). The AUROC was 0.910 with 8{,}000 diverse documents at $2^{22}$, and 0.639 with 12{,}350 bank documents at $2^{24}$.

\subsection{Attribution with abstention}
\label{sec:keylessattr}

Among eight Qwen2.5-7B configurations on new prompts, the observer named 53.1\% of the watermarked documents correctly (Table~\ref{tab:jointattr}). Among texts from the eight candidate configurations, 99.1\% of the assigned names were correct, and the observer abstained on almost all other documents. Each reference histogram carries the preferences of one configuration, so the largest normalized histogram score points to the configuration under which a document was generated. With per-configuration thresholds, false naming grew with the number of candidates, so we use the joint threshold (Appendix~\ref{sec:attribution}). Among the five 64-bit configurations, attribution was as precise.

Among 16 configurations, as many as the sources of Aremu et al.~\cite{aremu2026}, 98.0\% of the assigned names were correct. On 9{,}984 fresh unwatermarked documents with frozen thresholds, the observer falsely named about 1\% (Table~\ref{tab:jointattr}). Where watermarked text is rare, most names can still be wrong. If only 1\% of texts came from these configurations and the rest were clean, precision would fall to 34.3\% for eight candidates. For 16 candidates, it would fall to 26.7\% (Appendix~\ref{sec:attribution}). Text of configurations outside the candidate set was named for 1.2 to 1.5\% of its documents.

With 7B reference histograms, forced choice was correct for nearly all Qwen2.5-1.5B and 3B documents (Table~\ref{tab:jointattr}). Their 7B thresholds, however, falsely named 5.5\% of clean 3B text on seen prompts (Table~\ref{tab:jointattrmore}). For Gemma, the weakest watermark, the observer nearly always abstained.

\begin{table}[t]
\centering\small
\caption{Conditional precision was 98.0\% or above wherever the observer named 50 or more documents. AUROC: keyless detection; other columns: attribution under the joint threshold; 240 tokens. Reference: prompts of the 150 reference documents (diverse: 250, tested on the other 744); 7B: histograms from 7B text. $k$: candidates. Cond.: share correct among the named watermarked documents of the candidates (counts below 50 named). At 1\%: precision if 1\% of documents came from the candidates and the rest were clean text. Falsely named: rows 1--3 on 9{,}984 fresh clean documents. Rows 7--8: three of the eight configurations. ---: no fresh clean set. $^\ast$Five 64-bit configurations. Counts: Table~\ref{tab:jointattrmore}.}
\label{tab:jointattr}
\setlength{\tabcolsep}{2.8pt}
\begin{tabular}{@{}lllrccccccc@{}}
\toprule
 & & & & Detection & \multicolumn{2}{c}{Watermarked (\%)} & \multicolumn{2}{c}{Precision (\%)} & \makecell{Forced\\choice} & \makecell{Falsely\\named} \\
\cmidrule(lr){5-5}\cmidrule(lr){6-7}\cmidrule(lr){8-9}
Scored text & Prompts & Reference & $k$ & AUROC & Correct & Abstained & Cond. & At 1\% & (\%) & (\%) \\
\midrule
Qwen2.5-7B & new & bank & 8 & 0.973 & 53.1 & 46.4 & 99.1 & 34.3 & 91.0 & 1.0 \\
Qwen2.5-7B & new & bank & 16 & 0.971 & 44.0 & 55.1 & 98.0 & 26.7 & 85.4 & 1.2 \\
Qwen2.5-7B$^\ast$ & new & bank & 5 & 0.973 & 60.0 & 39.4 & 99.1 & 27.6 & 93.1 & 1.6 \\
\addlinespace
Qwen2.5-7B$^\ast$ & diverse & bank & 5 & 0.990 & 73.8 & 25.7 & 99.3 & --- & 96.2 & 1.3 \\
Qwen2.5-7B$^\ast$ & diverse & diverse & 5 & 0.996 & 86.7 & 13.2 & 99.8 & --- & 98.7 & 0.4 \\
\addlinespace
Qwen2.5-14B$^\ast$ & new & bank & 5 & 0.992 & 81.6 & 18.1 & 99.6 & --- & 98.2 & 1.2 \\
Qwen2.5-1.5B & new & 7B, bank & 8 & 1.000 & 99.5 & 0.5 & 100.0 & --- & 99.8 & 0.9 \\
Qwen2.5-3B & new & 7B, bank & 8 & 0.998 & 84.5 & 15.5 & 100.0 & --- & 99.3 & 0.0 \\
SmolLM2-1.7B & new & bank & 4 & 0.996 & 80.1 & 19.6 & 99.6 & --- & 99.6 & 0.9 \\
Gemma-3-4B & new & bank & 6 & 0.669 & 1.2 & 98.8 & 17/17 & --- & 55.7 & 0.9 \\
\bottomrule
\end{tabular}
\end{table}

\subsection{Limits of keyless detection}
\label{sec:keylesslimits}

For a weak watermark, the observer needed more reference text. Gemma-3-4B had a keyed effect size of about 4 clean-score standard deviations, against 11 for SmolLM2-1.7B, and the lowest keyless AUROC in Table~\ref{tab:jointattr}. With 950 reference documents of two configurations, the Gemma AUROC rose to 0.796.

Under a change of prompt distribution, the ranking of configurations survived, and the thresholds needed recalibration (Appendix~\ref{sec:attribution}). After recalibration, the per-configuration attribution thresholds also named 22 of 300 clean documents (7.3\%). On bank prompts, the same rule named 17 of 240 (7.1\%).

Under thresholds frozen on bank text of the reference prompts, the detectors flagged 10 to 26\% of watermarked diverse-prompt documents and no unwatermarked one. After recalibration, they flagged 74 to 90\%. Conversely, under a bank threshold, a detector with 8{,}000 diverse reference documents flagged 17.3\% of unwatermarked diverse-prompt text (Appendix~\ref{app:keylesssize}). Dao et al.~\cite{dao2026} also report that false-positive control can fail for a fixed key and under distribution shift.

Two further conditions lowered keyless power (Appendix~\ref{app:keylesslimits}). On seen prompts, with 900 unwatermarked documents beside 150 watermarked reference documents, the AUROC fell from 0.988 to 0.764. Paraphrase lowered keyless and keyed detection together (Table~\ref{tab:paraphrase}), as earlier work reports for keyed detectors~\cite{krishna2023,sadasivan2023,han2025synguard}. A variant with a clean-text baseline flagged 3.3 to 7.8\% of human text at $2^{16}$ and up to 99.8\% at larger tables. We therefore use equation~\eqref{eq:keyless} for open-world claims.

\section{Effective-key recovery, watermark forgery and evasion}
\label{sec:recovery}

When the table seed is searchable, the search correlates the base-index histogram with candidate tables and recovers the effective key (Algorithm~\ref{alg:recovery}; Section~\ref{sec:recdocs}). An attacker then uses the recovered key to forge the watermark and evade the provider's detector offline (Sections~\ref{sec:recscore} to~\ref{sec:residual}).

\subsection{Recovery accuracy and cost}
\label{sec:recdocs}
\label{sec:seedzero}
\label{sec:receval}
\label{sec:layerwise}
\label{sec:endpoints}

Algorithm~\ref{alg:recovery} named the true seed or abstained, and it named no wrong seed in our tests. We run the search on random corpora of the recovery set (Section~\ref{sec:setup}). For the complete offset set, we draw 40 random corpora per configuration and corpus size. We report three recovery endpoints: seed identification (the search names the true seed), aggregate parity and the complete offset set. Aggregate parity means that a detector built on the recovered key has a true-positive rate within two percentage points of the provider's. Appendix~\ref{app:endpoints} defines all five endpoints, including faithful replication of individual decisions~\cite{jagielski2020}.

Over 177 decisions on the recovery set, at families of $2^{8}$ to $2^{20}$ seeds, the search named the true seed 137 times and abstained 40. On diverse prompts, the search named the true seed in 229 of 275 further decisions and abstained in the other 46 (Appendix~\ref{app:diverse}). With the true seed removed from the family, no wrong candidate reached the threshold of 6. On 774 unwatermarked corpora of model and human text, the search accepted no seed, and the largest robust $z$ was 5.79 (Table~\ref{tab:nullpools}). On 200 disjoint corpora, the 95\% upper bound on the false-accept rate at $2^{16}$ seeds is 1.49\% (Appendix~\ref{app:nulls}).

The search needed more documents to recover all 30 offsets than to identify the seed, because it recovers the deepest tournament layer last (Appendix~\ref{app:layerwise}). On the recovery set, the seed was named in every corpus from 8 documents (Table~\ref{tab:recovery}). All 30 offsets matched in nine of ten corpora from 275 documents. Once the seed ranked first, hidden-seed and known-table recovery had the same offset overlap (Figure~\ref{fig:knownunknown}). From 150 documents of each attack-set configuration, the search recovered every offset in three of five configurations, and 28 and 29 in the other two. On one H100, a search over $2^{20}$ seeds took 22.7~s.

With the default seed 0, the search also recovered the effective key at $q = 2^{24}$, because the table is public at that seed (Appendix~\ref{app:seedzero}). On three Gemma-3-4B configurations, the search named every seed from 150 documents, and offset recovery was partial (Appendix~\ref{sec:recgemma}). In corpora diluted with unwatermarked text, the search needed more watermarked documents (Appendix~\ref{sec:mixed}).

\subsection{The reconstructed scoring rule}
\label{sec:recscore}

The recovered effective key and the public construction are enough to reconstruct the provider's mean scoring rule. Equation~\eqref{eq:score} uses only the effective key: the table seed $s$ and the 30 offsets $c_\ell$ (Section~\ref{sec:keyprotects}). An \textbf{attacker} is an observer that recovers them as $\hat s$ and $\hat c_\ell$ (Algorithm~\ref{alg:recovery}) and uses them against the provider's detector. The attacker then computes the reconstructed document score of any text $x$ at its public base indices:
\begin{equation}
\hat{\bar g}(x) \;=\; \frac{1}{|P(x)|}\sum_{i \in P(x)} \frac{1}{m}\sum_{\ell=1}^{m}
T_{\hat s}\big[\,\big(B(x_i) + \hat c_\ell\big) \bmod q\,\big] .
\label{eq:recscore}
\end{equation}
With exact recovery, $\hat{\bar g}(x) = \bar g(x)$ for every text, so the attacker ranks texts as the provider's detector does. The search returns the offsets as an unordered set, as Bettucci~\cite{unsynth} noted, and equation~\eqref{eq:recscore} needs no layer order.

A \textbf{watermark forgery} is attacker-produced text with a positive decision of the provider's detector, $\bar g(x) > \tau$. A \textbf{watermark evasion} is provider-watermarked text that the attacker edits to a negative decision, $\bar g(x) \le \tau$. The threshold $\tau$ is not part of the effective key, so the attacker acts on $\hat{\bar g}$ and its own estimate $\hat\tau$. Selection on $\hat{\bar g}$ is \textbf{offline}: the attacker sends no detector query and uses no weights or logits of the provider's model (Table~\ref{tab:resources}).

\subsection{Selection and protocol}
\label{sec:manip}

The attacker uses the reconstructed score to choose paraphrases, and we test each choice against the provider's detector and a meaning judge. Algorithm~\ref{alg:select} ranks up to 16 candidate paraphrases of each sentence by $\hat{\bar g}$: one pass for forgery, greedy descent for evasion. In evasion, the attacker stops at the first state with $\hat{\bar g} \le \hat\tau$, the \textbf{attacker score stop}. Earlier attacks also select on watermark evidence~\cite{cai2024,jovanovic2024,wu2024scts}. The new element here is the scoring rule that the selection uses.

\begin{algorithm}[t]
\caption{Selection under the recovered scoring rule}
\label{alg:select}
\begin{algorithmic}[1]
\Require document split into sentences $u_1,\dots,u_n$; recovered table and offsets;
         candidate generator; direction $\sigma \in \{+1, -1\}$; for evasion, the threshold estimate $\hat\tau$
\State for each sentence, obtain up to 16 paraphrases from the candidate generator, with the
       passage in view
\If{$\sigma = +1$} \Comment{forgery: one pass, left to right}
  \For{$i = 1, \dots, n$}
    \State replace $u_i$ by the variant that yields the highest $\hat{\bar g}$ over the prefix so far
  \EndFor
\Else \Comment{evasion: greedy descent}
  \Repeat
    \State among all single replacements of a not-yet-replaced sentence, apply the one with the
           lowest $\hat{\bar g}$
  \Until{$\hat{\bar g} \le \hat\tau$ or no replacement remains}
\EndIf
\State \Return the edited document
\end{algorithmic}
\end{algorithm}

We test selection on the attack set (Section~\ref{sec:setup}), with offsets recovered from 150 published documents of each configuration. We score a 240-token prefix against a per-configuration $\tau$ at a nominal 1\% false-positive rate. For evasion, the attacker edits 150 watermarked documents that the detector flagged before the attack. An attempt counts as a \textbf{joint success} when the decision moves as intended and a blinded language-model judge rates the meaning as preserved~\cite{marksec} (Appendix~\ref{app:judge}). The controls are no selection, a wrong key with random offsets, and a blind control that edits without any score.

The attacker sets $\hat\tau$ at the 99th percentile of its own scores on the 400 unwatermarked calibration documents that set $\tau$. With shared calibration documents, any gap between $\hat\tau$ and $\tau$ comes from the scoring rule, and the attacker has an advantage (Section~\ref{sec:limitations}).

\subsection{Forgery and evasion}
\label{sec:forgery}
\label{sec:evasion}

\begin{figure}[t]
\centering
\includegraphics[width=\linewidth]{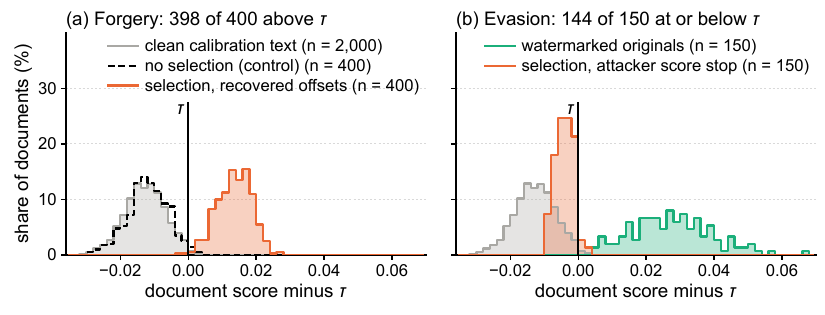}
\caption{With selection under the recovered offsets, the attacker moved document scores across $\tau$ in both directions. Histograms of the provider's document score minus $\tau$, over a 240-token prefix, as shares of each group. (a)~Forgery: 398 of 400 selected targets scored above $\tau$, against 8 of 400 without selection (dashed). (b)~Evasion: 144 of 150 watermarked documents ended at or below $\tau$ at the attacker score stop. Gray: 2{,}000 clean calibration scores.}
\label{fig:bidirectional}
\end{figure}

With selection under the recovered offsets, the attacker moved the provider's decision in both directions (Figure~\ref{fig:bidirectional}). Joint forgery success was 94.3\% with the recovered offsets and with the true offsets alike (Table~\ref{tab:shapes}). Under the provider's detector, every control stayed at or below 2.5\%. With offsets recovered from 20 documents, fewer than aggregate parity requires, joint success was still 86.3\%. Forgery transferred to the Bayesian detector of Hugging Face Transformers~\cite{dathathri2024,hfsynthid2024} and to the depth-weighted detector~\cite{dathathri2024} (Table~\ref{tab:threedetectors}).

The attacker can also convert the recovered offsets to equivalent layer keys through the inverse of $M$ modulo $q$. With these keys, the shipped watermark processor runs unmodified. The attacker then rewrote text with the provider's 7B weights under these keys. Joint forgery success was 69.1\% on scored rewrites, against 69.4\% under the true key.

At the attacker score stop, joint evasion success was 93.3\%, and the attacker rewrote 23.1\% of the sentences (Table~\ref{tab:evasionarms}). Each failure counts as 100\% of the sentences. The blind control rewrote 61.9\% at the provider-crossing stop, the first state at or below $\tau$. Only the provider can compute this stop. All six documents that $\tau$ still flagged (Figure~\ref{fig:bidirectional}b) came from the two configurations with 28 and 29 recovered offsets.

The evaded scores sit just below $\tau$, because the attacker stops at its first passing state. Documents that end this close to $\tau$ still carry layer-weighted evidence. The attacker cannot compute the two other detectors, because they use the layer order that the recovered offsets lack (Section~\ref{sec:recscore}). At the attacker score stop, joint success was about half under the depth-weighted detector (Table~\ref{tab:threedetectors}). The gap is the attacker's score of the original document minus $\hat\tau$. With a stop a quarter of the gap below $\hat\tau$, joint success was at least 90.7\% under every detector.

\subsection{Edit budget and residual tests}
\label{sec:residual}
\label{sec:keylessres}

\begin{figure}[t]
\centering
\includegraphics[width=\linewidth]{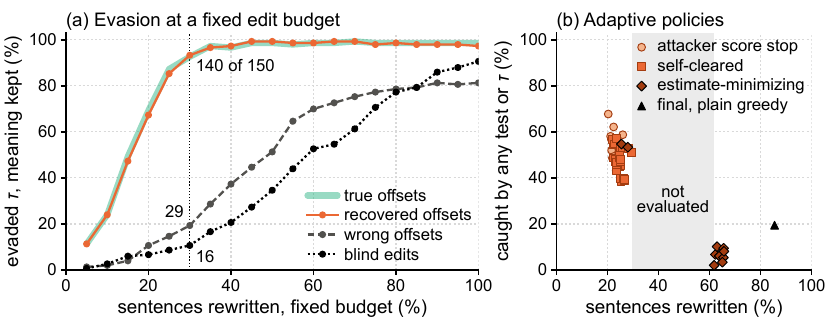}
\caption{With recovered offsets, the attacker evaded $\tau$ more often than both controls at every edit budget (a). With residual tests, the attacker rewrote more sentences to keep the caught share below 11\% (b). (a)~Joint evasion success after a fixed share of sentences is rewritten, 150 documents per point. Wrong offsets and blind edits are controls. (b)~Share of published states that a residual test or $\tau$ flagged, one point per adaptive policy; 139 to 149 documents per point (Table~\ref{tab:fig5bdenoms}). Black triangle: plain greedy descent at its final state.}
\label{fig:editbudget}
\end{figure}

\begin{table}[t]
\centering\small
\caption{Residual tests caught most plain evasions at the attacker score stop, and eight steered policies kept the caught share below 11\%. Keyless: 1\% false flags. Any: $b$, $\bar g_{\min}$, keyless or $\tau$, tests calibrated jointly. Sentences rewritten: mean over published states; Table~\ref{tab:evasionarms} counts each failure as 100\%.}
\label{tab:residual}
\begin{tabular}{@{}llrrr@{}}
\toprule
Published text & Check & $n$ & Sentences rewritten (\%) & Flagged (\%) \\
\midrule
Genuine watermarked text            & keyless & 148 & 0          & 64.2 \\
Plain greedy, attacker score stop   & any     & 149 & 20.3       & 67.8 \\
                                    & keyless & 148 &            & 14.2 \\
Plain greedy, final state           & any     & 149 & 85.5       & 19.5 \\
Steered, estimate-minimizing & any     & 148 & 61.8--65.6 & 2.0--10.1 \\
\bottomrule
\end{tabular}
\end{table}

At every fixed edit budget from 5 to 100\%, the attacker with recovered offsets evaded $\tau$ more often than either control (Figure~\ref{fig:editbudget}a). At a 30\% budget, joint success was 93.3\% (140 of 150 documents), against 10.7\% (16) for the blind control. The true-offset and recovered-offset curves overlap at every budget. At each budget, every attacker rewrote the same share of sentences, and the wrong-offset control differs from the attacker only in its scores. Under the Bayesian detector, the recovered-offset curve stayed within 3 percentage points of the mean-score curve (Appendix~\ref{app:detectors}).

The provider can also apply residual tests, which use evidence other than the mean score (Table~\ref{tab:residual}). Tournament sampling can raise g-values only where the provider's model is uncertain, so the slope $b$ tests whether high g-values track that uncertainty. The window statistic $\bar g_{\min}$ flags a stretch too low for clean text, and the keyless detector (Section~\ref{sec:keyless}) is the third test. The consistency statistic $D$, a spoofing-artifact test in the sense of Gloaguen et al.~\cite{gloaguen2025}, compares the mean g-value at high-entropy and low-entropy positions.

The tests caught most evaded documents of Figure~\ref{fig:bidirectional}b, mainly through $b$ (Appendix~\ref{sec:stopping}). By the final state, plain greedy descent removed the slope evidence and produced windows below clean text, which $\bar g_{\min}$ flagged. The statistic $D$ flagged 30.9\% of selection forgeries and passed rewriting forgeries, genuine samples from a watermarked decoder (Appendix~\ref{app:forgeryresid}). The keyless detector flagged 3 of 400 selection forgeries, because the histogram score measures similarity to one corpus (Appendix~\ref{app:keylessresidual}).

To keep the caught share below 11\%, the attacker rewrote about three times as many sentences as plain greedy descent (Table~\ref{tab:residual} and Figure~\ref{fig:editbudget}b). An adaptive attacker steers and stops on its own estimates of $b$, $\bar g_{\min}$ and the histogram score (Algorithm~\ref{alg:stop} in Appendix~\ref{app:adaptive}). The attacker that steered against all three tests evaded them and $\tau$ with judge-rated meaning preservation on 143 of the 148 documents. We evaluated no policy between about 30 and 60\% of the sentences, so Figure~\ref{fig:editbudget}b does not bound the necessary edits from below. The rule that combines the three tests with $\tau$ flagged 3.62\% of fresh unwatermarked document scores, against 1.61\% for $\tau$ alone (Section~\ref{sec:limitations}).

\section{Discussion}
\label{sec:disc}

\subsection{Design implications}
\label{sec:discussion}

The observer reads the base-index histogram for two uses: keyless detection with attribution, and recovery of the effective key. The histogram stays public under every key (Section~\ref{sec:effectivekey}). Neither of the two measured design changes, a wider seed and a larger table, protected both uses (Table~\ref{tab:design}).

\begin{table}[t]
\centering\small
\caption{Neither measured design change protected both uses of the base-index histogram; only the key-dependent index, which we did not evaluate, would act on both. We measured rows 1 and 2. Keyless detection: AUROC on new prompts; attribution covers strong watermarks. No measured cost: keyed TPR was 99.0\% or above.}
\label{tab:design}
\setlength{\tabcolsep}{4pt}
\begin{tabular}{@{}>{\raggedright\arraybackslash}p{0.2\linewidth}>{\raggedright\arraybackslash}p{0.18\linewidth}>{\raggedright\arraybackslash}p{0.17\linewidth}>{\raggedright\arraybackslash}p{0.13\linewidth}>{\raggedright\arraybackslash}p{0.2\linewidth}@{}}
\toprule
Design change & Keyless detection and attribution & Effective-key recovery & Keyed detection & Evidence \\
\midrule
Wider seed: 64 bits, CUDA-built table & Unprotected & Protected against our search & No measured cost & Section~\ref{sec:keylessseed}; Table~\ref{tab:keylesstable} \\
\addlinespace
Larger table: $2^{16}$ to $2^{24}$ entries & More reference text needed & Unprotected at seed 0 & No measured cost & Sections~\ref{sec:keylesstable} and~\ref{sec:seedzero} \\
\midrule
Key-dependent index (proposed) & Would remove the public grouping & Would remove the collapse & Not measured & Table~\ref{tab:ablation}; equation~\eqref{eq:collapse} \\
\bottomrule
\end{tabular}
\end{table}

\paragraph{Seed width and search cost.} Whether a seed family is searchable depends on the attacker's compute. On one H100, at the throughput of Section~\ref{sec:receval}, a search of $2^{32}$ seeds needs about 26 hours (Figure~\ref{fig:knownunknown}a). A search of $2^{64}$ seeds needs about $10^{7}$ years. With a speedup by a factor $A$, the attacker gains only $\log_2 A$ bits, and the abstention threshold rises to $z^\ast \approx 6.9$ at $2^{32}$ (Algorithm~\ref{alg:recovery}). In our stack, seeds that differed only in their upper 32 bits gave identical CPU tables in 100 of 100 pairs. Their CUDA tables were identical in 0 of 100 pairs (Appendix~\ref{app:protocol}).

\paragraph{Key rotation.} With key rotation, published text contains several key epochs, and in diluted corpora, the search needed more watermarked documents to identify a seed (Appendix~\ref{sec:mixed}). The provider's own detection corpus also splits at each rotation, and in corpora with two configurations, both true seeds exceeded the search threshold. At $2^{16}$, the observer needs a few dozen reference documents to detect one epoch without the key (Section~\ref{sec:keylessnew}). Water-Bag~\cite{liu2025waterprobe} also merges several keys, to hide the presence of a watermark from crafted prompts.

\paragraph{A key-dependent index.} Because the hash recurrence is affine, the effective-key collapse also holds for a key folded in earlier (Appendix~\ref{app:protocol}). With a keyed pseudorandom function in place of $H$, both the collapse and the public grouping would disappear (Table~\ref{tab:design}). Each n-gram would then carry its own preference, as under the random hash of Table~\ref{tab:ablation}. On a green-list watermark with a one-token context, naive Bayes on token-pair counts chose the right key among eight for 83.6\% of documents. With a four-token context, the classifier stayed at chance, so a keyed index may need a wide context (Appendix~\ref{app:keylessbase}). The detection power and sampling throughput of such an index need a test.

\subsection{Limitations}
\label{sec:limitations}

\paragraph{Scope.} All results concern one implementation and no production system; recovery and attacks use two model families, and keyless detection uses three. The $2^{16}$ and $2^{20}$ seed families are research settings that make an exhaustive search verifiable. With a 64-bit seed, the search abstained; the collapse still applies, and other methods may recover the effective key. The table depends on the device and the PyTorch version~\cite{paszke2019}, so a reproduction should record both and a table hash. We did not evaluate the key-dependent index of Section~\ref{sec:discussion}.

\paragraph{Attack evaluation.} The attacker variants use different resources (Table~\ref{tab:resources}), so their results do not describe one attacker. The attacker shares the provider's calibration documents; with independent sources, joint evasion success at the attacker score stop was 77.3 to 86.0\% (Appendix~\ref{app:evasionstop}). The residual tests rest on five attack-set configurations, too few for a cluster-level interval when all five rates are zero. The combined thresholds match the false-flag budget on calibration negatives only (Appendix~\ref{app:adaptive}).

\paragraph{Meaning judge.} A stronger judge read 29 evaded documents of one configuration that the model judge had accepted. The stronger judge accepted all 29 and rejected every copy with one planted factual change. A repeat pass of the model judge agreed with the first pass on 91.0\% of 400 forgeries (Appendix~\ref{app:judge}). In a blinded audit of 120 pairs, one annotator accepted all 10 planted factual changes. From this audit, we could not estimate how often the model judge accepts a change of meaning. At the 30\% budget, fluency fell from 3.95 to 3.75 of 5, so headline rates concern less fluent text.

\paragraph{Keyless scope.} The keyless results cover unedited text, one prompt bank, one distribution of diverse prompts and three human domains: news, Wikipedia and web text. The default reference histogram uses 150 documents, the largest number that every configuration supports, and the largest reference histograms rest on one or two configurations. The keyless model of Appendix~\ref{app:keylesstheory} takes its constant $c_h$ from Qwen2.5-7B and its text exponents from one model and one bank. Attribution has low precision where watermarked text is rare. At 1\% prevalence, about a third of the names would be correct (Section~\ref{sec:keylessattr}).

\section{Conclusion}
\label{sec:conclusion}

In table-based SynthID-Text, the watermark is exposed through public base indices, which any observer can count in published text.
The observer ranked documents on new prompts and chose among configurations from reference histograms alone, and it needed unwatermarked model text for thresholds and abstention.
Almost every configuration that the observer named for a strong watermark was correct.
In all three model families, a 64-bit table seed and a 16-bit one yielded equivalent keyless AUROC on new prompts.
For seeds in enumerable families, we recovered the effective key, which an attacker used for watermark forgery and evasion against the provider's detector.
The scoring rule therefore stayed private only for seeds outside all searchable families.

A larger table raised the amount of reference text that the observer needed, and no measured design change hid the histogram (Table~\ref{tab:design}).
An untested design, a key-dependent index, may remove the public grouping and the collapse; its detection power and sampling throughput need a test (Section~\ref{sec:discussion}).
Two further questions remain open: whether a keyless statistic can survive paraphrase, and how these findings apply to production systems that use other hashing.

\section*{Broader impact}

We measure what an observer can recover from watermarked text, so the paper describes an offensive capability, and we judge that publication is justified. In each attack, effective-key recovery needs seconds of compute and, in the tested recovery benchmark, at most a few hundred documents. The detector outcome depends little on the candidate generator (Appendix~\ref{sec:capability}). The quality loss of every attack depends on that generator and the selection policy.

Providers set the barrier to each use through the choice of table seed, the table size and key rotation (Section~\ref{sec:discussion}). We used a public implementation~\cite{hfsynthid2024} with default parameters and our own generated corpora. We probed no production system and collected no third-party watermarked content.

\paragraph{Responsible disclosure.} We notified the Hugging Face Transformers maintainers on 2026-11-13. The notice covered the affected implementation, SynthID-Text in releases 4.46.0 through 5.22.2, and the effective-key collapse with a secret table seed. The notice also covered the limits of the mitigations in Section~\ref{sec:discussion}. The reproduction package contains no secret of any production system and no third-party data.

\section*{Acknowledgments}
We thank Hui Gao and Bo Qu for their support.

\section*{Use of large language models}
We used large language models to help write code, run and check analyses, and edit and review the text. The authors designed the study, checked the reported results against the experiment outputs, and take full responsibility for the content. The language models that act as experimental components, the generators, the proxy model and the meaning judge, are described in Section~\ref{sec:setup} and Appendix~\ref{app:judge}.

\appendix
\clearpage

\section*{Appendix map and notation}

Each appendix gives the protocol and the further evidence for the body sections in its second column.

\medskip
\noindent
{\small
\begin{tabular}{@{}l p{0.21\linewidth} p{0.62\linewidth}@{}}
\toprule
Appendix & Supports & Claims it backs \\
\midrule
\ref{app:protocol} & Sections~\ref{sec:effectivekey}, \ref{sec:setup}, \ref{sec:discussion} & The collapse at other table sizes; seed bits of CPU and CUDA tables; models, protocol and calibration \\
\ref{app:cost} & Sections~\ref{sec:fftrecovery}, \ref{sec:recdocs} & Search rules and FFT speed; the five endpoints and the documents they needed; null behavior; layer-wise recovery; seed 0, Gemma, mixed corpora \\
\ref{app:keyless} & Section~\ref{sec:keylesssec} & Keyless protocol, populations, controls and seed width; fidelity to the keyed detector; human text; representation; table size; attribution; limits \\
\ref{app:keylesstheory} & Sections~\ref{sec:keylessmech}, \ref{sec:keylesswhy}, \ref{sec:limitations} & A first-order model of keyless power; the power law in reference text \\
\ref{app:manipmore} & Sections~\ref{sec:recscore}--\ref{sec:forgery} & Attacker resources and candidates; forgery; evasion and its stops; the two other detectors; candidate generators \\
\ref{app:adaptive} & Section~\ref{sec:residual} & Residual statistics; evidence after evasion; an adaptive attacker; combined thresholds \\
\ref{app:judge} & Sections~\ref{sec:manip}, \ref{sec:limitations} & Judge settings and prompts; judge validation; the annotation audit \\
\ref{app:related} & Section~\ref{sec:effectivekey} & Keyless detection and attribution in prior work; recovery, stealing, spoofing and scrubbing; schemes and removal \\
\bottomrule
\end{tabular}
}

\medskip
Table~\ref{tab:notation} lists the symbols that more than one part of the paper uses.

\begin{table}[htb]
\centering\small
\caption{Symbols and the place where each is defined.}
\label{tab:notation}
\setlength{\tabcolsep}{4pt}
\begin{tabular}{@{}lp{0.56\linewidth}l@{}}
\toprule
Symbol & Meaning & Defined in \\
\midrule
$T$, $q$ & sampling table and its size, default $q = 2^{16}$ & Section~\ref{sec:construction} \\
$s$ & table seed & Section~\ref{sec:construction} \\
$\ell$, $m$ & tournament layer and number of layers, $m = 30$ & Section~\ref{sec:construction} \\
$k_\ell$, $H$ & layer key and public hash & Section~\ref{sec:construction} \\
$g_\ell(x)$ & g-value of an n-gram $x$ at layer $\ell$ & Section~\ref{sec:construction} \\
$M$ & odd multiplier of the hash recurrence & Section~\ref{sec:effectivekey} \\
$B(x)$, $v$ & base index of $x$, and one index entry & Section~\ref{sec:effectivekey} \\
$c_\ell$ & effective offset of layer $\ell$ & Section~\ref{sec:effectivekey} \\
$h[v]$ & base-index histogram of a corpus; for one configuration, its reference histogram & Sections~\ref{sec:effectivekey}, \ref{sec:keyless} \\
$\bar g$, $\hat{\bar g}$ & document score, and the attacker's reconstruction of it & Sections~\ref{sec:construction}, \ref{sec:recscore} \\
$\tau$, $\hat\tau$ & detector threshold, and the attacker's estimate of it & Sections~\ref{sec:construction}, \ref{sec:recscore} \\
$N$ & scored positions in a corpus, or tokens of the reference documents & Section~\ref{sec:fftrecovery} \\
$S(c)$, $J(s)$ & offset evidence, and validation score of seed $s$ & Section~\ref{sec:fftrecovery} \\
$z$, $z^\ast$ & robust $z$ of the best seed, and its threshold & Section~\ref{sec:fftrecovery} \\
$\mathcal{F}$, $\mathcal{D}$, $\mathcal{V}$ & declared seed family, discovery half and validation half (calligraphic $\mathcal{D}$ is not the statistic $D$) & Section~\ref{sec:fftrecovery} \\
$\delta_\ell$ & elevation of layer $\ell$ & Section~\ref{sec:keylessmech} \\
$P_0(v)$, $P_{\mathrm{wm}}(v)$ & frequency of index entry $v$ in clean and in watermarked text & Section~\ref{sec:keylessmech} \\
$r(v)$, $V_r$ & tilt of index entry $v$, and its variance over $v$ & Section~\ref{sec:keylessmech}, Appendix~\ref{app:keylesstheory} \\
$w(v)$ & weight of index entry $v$ in the histogram score & Section~\ref{sec:keyless} \\
$s_k$, $z_k$ & histogram score for candidate $k$, and its normalized form $(s_k - \mu_k)/\sigma_k$ & Section~\ref{sec:keyless} \\
$d$ & keyed effect size, in standard deviations of the unwatermarked document score & Appendix~\ref{app:keylesstheory} \\
$L$ & scored positions of one document & Appendix~\ref{app:keylesstheory} \\
$d'$ & keyless separation, $\sqrt{2}\,\Phi^{-1}(\mathrm{AUROC})$ & Appendix~\ref{app:keylesstheory} \\
$U(N)$ & distinct n-grams in $N$ reference tokens & Appendix~\ref{app:keylesstheory} \\
$t$, $c_q$ & reference tokens per table entry, and the scale of the power law & Appendix~\ref{app:keylesslaw} \\
$D$ & consistency statistic & Section~\ref{sec:residual} \\
$b$ & slope of the observed elevation against the elevation that the provider's decoding predicts & Section~\ref{sec:residual}, Appendix~\ref{app:adaptive} \\
$\bar g_{\min}$ & lowest window mean g-value of a document & Section~\ref{sec:residual}, Appendix~\ref{app:adaptive} \\
$\varepsilon$ & band width of Algorithm~\ref{alg:stop} & Appendix~\ref{app:adaptive} \\
\bottomrule
\end{tabular}
\end{table}

\section{Implementation, environment and protocol}
\label{app:protocol}

The implementation tests below support Sections~\ref{sec:effectivekey} and~\ref{sec:discussion}, and the protocol supports Section~\ref{sec:setup}.

\begin{table}[t]
\centering\small
\caption{The attacker and the provider calibrate on the same documents. Each row gives the documents that set the listed thresholds, for each configuration except the pooled $D$ row. Held-out documents set no threshold. Section~\ref{sec:keylesssec} uses its own calibration sets (Table~\ref{tab:inventory}).}
\label{tab:calibration}
\setlength{\tabcolsep}{3pt}
\begin{tabular}{@{}p{0.22\linewidth}p{0.36\linewidth}rrp{0.22\linewidth}@{}}
\toprule
Threshold & Calibration documents & $n$ & Held out & Used in \\
\midrule
$\tau$ (provider), $\hat\tau$ (attacker) & unwatermarked model text, documents 1--400 of 480; $\hat\tau$ under the recovered offsets & 400 & 80 & Tables~\ref{tab:shapes}, \ref{tab:evasionarms}, \ref{tab:capability}; Figures~\ref{fig:bidirectional}, \ref{fig:editbudget} \\
$\bar g_{\min}$, $b$ on evaded text & the same 400, and 1{,}120 human passages (1{,}000 news, 120 Wikipedia) & 1{,}520 & --- & Table~\ref{tab:evasiondefense} \\
$b$, $\bar g_{\min}$, histogram score; the attacker's own estimates & unwatermarked model text, documents 1--240 of 480; the attacker's under its proxy model and own reference histogram & 240 & 240 & Table~\ref{tab:threeway}, Section~\ref{sec:keylessres}, Algorithm~\ref{alg:stop} \\
$D$ (forgery consistency) & genuine watermarked text: 7B rewriting under the true key, detector-positive, pooled & 352 & --- & Table~\ref{tab:consistency} \\
\bottomrule
\end{tabular}
\end{table}

\paragraph{Software.} The experiments use Python 3.12.11, Transformers 5.16.1~\cite{wolf2020}, PyTorch 2.11.0~\cite{paszke2019} and CUDA 12.8 on four H100 GPUs. The Transformers version is pinned, because no specification fixes the hash.

\paragraph{Implementation tests.} In the pinned stack, the CPU table was identical for seeds $s$ and $s + j\cdot 2^{32}$ in 100 of 100 random pairs. The CUDA table was identical in 0 of 100. The CPU and CUDA tables of one seed differed for 20 of 20 seeds. Table generation ran at 3{,}926 tables per second on one CPU thread. At that rate, the $2^{32}$ distinct CPU tables need about 13 days per process.

An exact emulation of the int64 hash confirmed equation~\eqref{eq:collapse} for every n-gram at $q = 2^{16}$ and $q = 2^{24}$. At $q$ = 60{,}000, 65{,}537 and $10^{6}$, the index matched the equation for 75\% of n-grams. Every other index was one $2^{64}$ carry away. A layer key folded in $r$ recurrence steps before the hash ends adds $k_\ell M^{r} \bmod q$, so the index keeps the form of equation~\eqref{eq:collapse}. A test of all six positions in a five-token n-gram, with 4{,}000 random trials each, confirmed this identity.

\paragraph{Auxiliary models.} The API candidate generator is \texttt{gemini-4-argon} (prompt in Appendix~\ref{app:candidates}). The open-weight candidate generators are \texttt{gemma-3-4b-it} in bf16 and the fp8 checkpoints of \texttt{gemma-3-12b-it} and \texttt{gemma-3-27b-it}. The proxy model is Qwen2.5-0.5B. The model judge is \texttt{claude-haiku-4-5@20251001}, with \texttt{claude-opus-4-5@20251101} as a second judge on subsamples (prompts in Appendix~\ref{app:judgeprompt}).

\paragraph{Protocol.} A sealed file holds the ground truth of each configuration. The attacker code never reads it, and the analysis opens it only to score frozen answers. A gate tests the prompt partition on content hashes. The gate also verifies that independent estimates, such as the two halves of the seed search, share no document. Unless a table or section names another method, every 95\% interval is a bootstrap that resamples whole clusters of configuration and source document. The prompt sets stay fixed in these resamples. The exceptions are Wilson intervals for counts, binomial bounds for null corpora and the 90\% Welch intervals of the seed-width equivalence test.

Four rules apply to every experiment. Reference documents exclude every evaluation document, every source of an evaded document and their near duplicates, and their number is the same for all configurations. A keyless result on new text uses prompts that no reference document used, and results on seen prompts carry that label. Every attacker stops on quantities that it can compute, and a stop that needs the provider's detector serves only for comparison. Every threshold comes from documents that it does not judge, and a combined rule is calibrated jointly and reported with its realized false-positive rate.

\paragraph{Reporting and calibration.} Rates and shares of counted items, such as documents, sentences and n-grams, are percentages, with differences in percentage points. AUROC, $R^2$, robust $z$, Jaccard and overlap indices, correlations and model constants are decimals. Populations under 50 documents are counts. Every threshold sits at a nominal 1\% rate (Table~\ref{tab:calibration}). Statistics that flag high values use the 99th percentile, and $\bar g_{\min}$ and $D$ use the 1st.

\section{Effective-key recovery in full}
\label{app:cost}

Section~\ref{sec:recdocs} reports that the search named the true seed or abstained, and that the complete offset set needed more documents than the seed.

\subsection{Rules of the seed search}
\label{app:searchrules}

Besides the steps of Algorithm~\ref{alg:recovery}, three rules governed every search. The search covers the complete declared family, which is smaller than the seed domain of the PyTorch generator. The true seed never enters a shortlist. Before any search, our table construction must match the shipped processor's table byte for byte for test seeds on the same device. The byte comparison uses no secret.

A fixed threshold of 6 would accept a wrong seed with normal-model probability 0.1\% at $2^{20}$ seeds and 1.6\% at $2^{24}$. The rate would rise to 23\% at $2^{28}$ and 99\% at $2^{32}$. The family-size term of $z^\ast$ caps this modeled rate at 1\%, and we added the term after the experiments. No positive experiment searched more than $2^{20}$ seeds, and every larger search abstained with $z$ below 6. We did not calibrate the robust $z$ as a test; searches without the true seed and Table~\ref{tab:nullpools} test it on our data.

\subsection{FFT scoring and search compute}

\begin{figure}[t]
\centering
\begin{subfigure}[t]{0.48\textwidth}
  \centering
  \includegraphics[width=\linewidth]{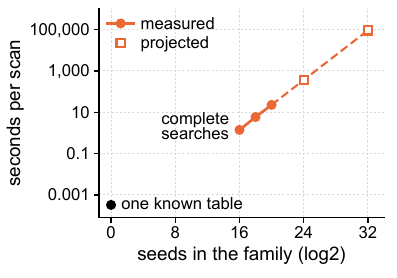}
  \caption{Time per complete scan against family size, log axes. Filled: measured; open: projected; black: one known table.}
  \label{fig:knownunknown-a}
\end{subfigure}\hfill
\begin{subfigure}[t]{0.48\textwidth}
  \centering
  \includegraphics[width=\linewidth]{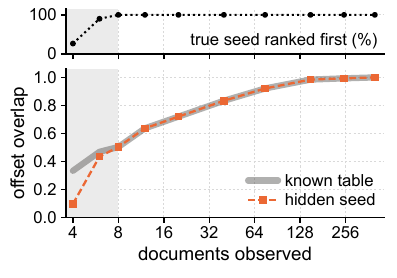}
  \caption{Offset overlap (the share of true offsets recovered) against documents: known table (gray), hidden seed (orange, dashed). Top strip: trials with the true seed ranked first (\%). Shading: true seed not yet ranked first in every trial.}
  \label{fig:knownunknown-b}
\end{subfigure}
\caption{Once the seed ranked first, hidden-seed recovery matched known-table recovery at about 4{,}300 times the compute ($2^{16}$ seeds, recovery set).}
\label{fig:knownunknown}
\end{figure}

Hidden-seed recovery matched known-table recovery once the seed ranked first, for about 4{,}300 times the compute (Figure~\ref{fig:knownunknown}). From 8 documents on, the two recoveries had the same offset overlap to three decimals in all 240 paired trials. At 4 and 6 documents, the true seed ranked first in 8 and 27 of 30 trials. Hidden-seed overlap then trailed by 0.237 and 0.034. On one H100, a known-table recovery needed $3.25\times10^{-4}$ s, and a complete search of the $2^{16}$ family 1.397 s with tables batched over 64 seeds.

The three evaluators of Table~\ref{tab:speedup} returned identical float64 scores, within $10^{-9}$, with one framework and vectorization over offsets on one device. The histogram-first method is faster from 800 documents, because its $O(q^2)$ correlation is independent of $N$. Each time is the mean over two seeds, which agreed within 1.5\%, of the minimum over eight timing windows of at least 50 ms. Unbatched, a direct scan of the $2^{16}$ family would take about 557 s at 8 documents and 6{,}423 s from 800. The measured search is batched, and a batched direct scan could close part of that gap.

\begin{table}[t]
\centering\small
\caption{FFT scoring was 71 to 691 times faster than the faster direct evaluator. Time in ms to score all $q = 65{,}536$ offsets of one table on one H100; each document has 310 scored positions. The position scan visits each scored position; the histogram-first method first bins the positions by base index. Bold: the faster direct evaluator, whose time the speedup divides by the FFT time.}
\label{tab:speedup}
\begin{tabular}{rrrrr}
\toprule
Documents & Position scan & Histogram-first & FFT & Speedup \\
\midrule
8       & \textbf{8.5}     & 98.0          & 0.120 & $71\times$ \\
80      & \textbf{48.9}    & 98.0          & 0.137 & $357\times$ \\
800     & 322.0            & \textbf{98.0} & 0.143 & $685\times$ \\
3{,}000 & 1{,}768.7        & \textbf{98.0} & 0.142 & $691\times$ \\
\bottomrule
\end{tabular}
\end{table}

\subsection{Recovery endpoints}
\label{app:endpoints}

Each of the five endpoints marks a different capability of the observer, from a named seed to matched decisions near the threshold. Each detector sets its threshold on its own scores of one calibration half of the negatives, split by source document, and is frozen before use.
\begin{enumerate}
\item \textbf{Seed identification.} The search names the true seed: the true seed ranks first in the declared family, and its robust $z$ exceeds $z^\ast$ (Algorithm~\ref{alg:recovery}).
\item \textbf{Partial detector.} The reconstructed detector achieves a stated true-positive rate at the provider's nominal 1\% false-positive rate.
\item \textbf{Aggregate parity.} The two true-positive rates differ by at most two percentage points. A tolerance replaces interval coverage, because a wide interval can cover the provider's rate without equivalence.
\item \textbf{Complete offset set.} The recovered offsets equal the true ones up to permutation. As Bettucci~\cite{unsynth} noted, one scan returns the offsets of every layer without a layer index, so they form an unordered set. Two of 30 independent offsets coincide with probability about 0.7\% per configuration; none of ours did.
\item \textbf{Faithful replication}~\cite{jagielski2020}. On the sixth of documents with the smallest margin $|\bar g(x) - \tau|$, the two detectors agree on every decision. Agreement above the majority decision of that sixth is the minimum requirement.
\end{enumerate}

The first four endpoints occur in this order as the corpus grows, and the first layer was recovered from 2 documents. From 8 documents, a partial detector achieved a true-positive rate of 50.0\%, against the provider's 71.0\%.

We measured faithful replication on one corpus of 300 documents per configuration, with unwatermarked model text as negatives. At 20 to 320 tokens, agreement exceeded the majority decision in all 25 cells of the five configurations. The lowest agreement was 73.6\%, against 60.9\%. In the closest cell, the detectors agreed on 81 of 82 decisions, against 80 for the majority decision. The detectors agreed on every decision at every length only in the two configurations with all 30 offsets. The other three missed one or two offsets.

Table~\ref{tab:recovery} lists the published documents that the seed, aggregate parity and the complete offset set needed (Section~\ref{sec:recdocs}). The offset rows interpolate the crossings in log corpus size.

\begin{table}[t]
\centering\small
\caption{The search named the seed from at most 40 published documents, and recovered all 30 offsets from a few hundred. Published documents needed for each recovery endpoint, by table size $q$: the recovery set at $2^{16}$ and two seed-0 configurations at $2^{24}$. Offset rows give the corpus size at which all 30 offsets matched in half and in nine of ten corpora. A dash marks a cell not measured.}
\label{tab:recovery}
\begin{tabular}{lcc}
\toprule
Endpoint & $q = 2^{16}$ & $q = 2^{24}$, seed 0 \\
\midrule
Seed named in every corpus                  & 8             & 40  \\
Aggregate parity of true-positive rates     & $\approx 150$ & --- \\
All 30 offsets, half of the corpora         & 149           & 233 \\
All 30 offsets, nine of ten corpora         & 275           & 476 \\
\bottomrule
\end{tabular}
\end{table}

\subsection{Seed decisions and null behavior}
\label{app:nulls}

The search named no wrong seed in 177 recovery-set decisions, and its null scores followed the normal model that sets $z^\ast$. The decisions cover the five recovery-set configurations at families of $2^{8}$, $2^{12}$ and $2^{16}$ seeds and the two 20-bit configurations at $2^{20}$. At 3 and 4 documents, the search abstained in all 30 decisions. The search named a seed in 7 of 17 decisions at 6 documents and in all 130 from 8 to 600. With the true seed removed, the best robust $z$ was at most 5.21, with medians of 4.18 at $2^{16}$ seeds and 4.73 at $2^{20}$. The Gaussian medians of the maximum, $\Phi^{-1}(2^{-1/|\mathcal{F}|})$, are 4.25 and 4.84.

On the 774 unwatermarked corpora (Table~\ref{tab:nullpools}), the median best $z$ of each pool lay near the Gaussian median of the maximum. Over 95 to 537 million pooled seed scores per family size, the frequency of $z$ above 4 and above 5 matched the normal tail. Neither set holds independent trials: the 177 decisions reuse configurations and documents, and null corpora of different sizes from one pool share documents. For independent corpora, the 95\% upper bounds on the false-accept rate would be 0.43\% at $2^{16}$ seeds and 3.6\% at $2^{20}$. Disjoint corpora, one corpus size per pool, give 1.49\% at $2^{16}$ seeds (200 corpora) and 7.98\% at $2^{20}$ (36 corpora).

\begin{table}[t]
\centering\small
\caption{The search accepted no seed on any of the 774 unwatermarked corpora, and the largest best robust $z$ was 5.79. Corpora of 4 to 150 documents, by text pool and family size. Five more corpora of 150 documents from the first pool were searched at $2^{24}$ (3) and $2^{28}$ (2) seeds.}
\label{tab:nullpools}
\begin{tabular}{lrr}
\toprule
Text pool & $2^{16}$ & $2^{20}$ \\
\midrule
Qwen2.5-7B unwatermarked text (480 documents) & 119 & 23 \\
Fresh Qwen2.5-7B unwatermarked text & 150 & 6 \\
Recovery-set negatives & 145 & 25 \\
Human passages (news and Wikipedia) & 155 & 27 \\
Gemma-3-4B unwatermarked text & 119 & --- \\
\midrule
Total & 688 & 81 \\
\bottomrule
\end{tabular}
\end{table}

\subsection{Layer-wise recovery}
\label{app:layerwise}

\begin{figure}[t]
\centering
\begin{subfigure}[t]{0.32\textwidth}
  \centering
  \includegraphics[width=\linewidth]{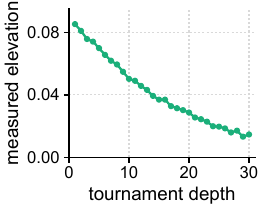}
  \caption{Measured elevation by tournament depth.}
  \label{fig:layerwise-a}
\end{subfigure}\hfill
\begin{subfigure}[t]{0.32\textwidth}
  \centering
  \includegraphics[width=\linewidth]{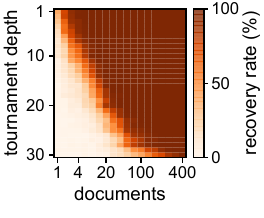}
  \caption{Recovery rate (\%) by depth (1 at the top) and corpus size, 1 to 400 documents.}
  \label{fig:layerwise-b}
\end{subfigure}\hfill
\begin{subfigure}[t]{0.32\textwidth}
  \centering
  \includegraphics[width=\linewidth]{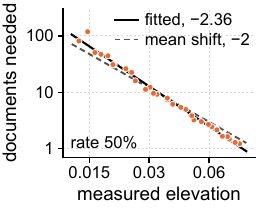}
  \caption{Documents for a recovery rate of 50\% against elevation, log axes. Solid: fitted slope $-2.36$; dashed: slope $-2$.}
  \label{fig:layerwise-c}
\end{subfigure}
\caption{Deeper tournament layers had lower elevation and needed more documents, along one power law. Recovery set, 40 random corpora per configuration and corpus size. A layer counts as recovered when the recovered set contains its true offset.}
\label{fig:layerwise}
\end{figure}

The documents that a layer needed followed its elevation $\delta_\ell$ (Section~\ref{sec:keylessmech}). The elevation falls with tournament depth, and the strongest layer has 6.4 times the elevation of the weakest (Figure~\ref{fig:layerwise}a). The deepest layer was the last recovered at every corpus size from 8 to 300 documents (Figure~\ref{fig:layerwise}b). For recovery in half of the trials, the strongest layer needed 1.2 documents and the weakest 119 (Figure~\ref{fig:layerwise}c). At 250 documents, over 200 trials, the complete set was recovered in 84.5\% of trials and the deepest layer in 85.0\%.

A mean-shift model motivates a power law. If each document adds an independent estimate of $\delta_\ell$ with standard deviation $\sigma_\ell$, a layer needs $N_\ell \propto \sigma_\ell^2/\delta_\ell^2$ documents. With similar $\sigma_\ell$, the exponent is $-2$. The estimated exponent was $-2.36\,[-2.41, -2.29]$ for recovery in half of the trials, with $R^2 = 0.99$ (Figure~\ref{fig:layerwise}c). For recovery in 80\% and 90\% of trials, it was $-2.36$ and $-2.37$, also with $R^2 = 0.99$.

The crossings interpolate on a grid from 1 to 400 documents, none at the grid floor, and the interval bootstraps configurations and layers. On the three Gemma-3-4B configurations, the exponent was $-2.55$ to $-2.78$, on the 20 to 23 layers that passed each criterion within 400 documents.

\subsection{Other corpora and settings}

Seed identification also succeeded on diverse prompts, at seed 0 with a $q = 2^{24}$ table, on a second model family and on mixed corpora.

\paragraph{Diverse prompts.}\label{app:diverse} The corpora come from the five attack-set configurations, and the search named no wrong seed. At 6 documents, the true seed ranked first in all 50 corpora, and the search named it in 41. The search named it in 15 of 50 corpora at 4 documents, 48 at 8 and all 125 from 12 to 40.

\paragraph{Seed 0.}\label{app:seedzero} On two seed-0 configurations with a $q = 2^{24}$ table, the search over a family of $2^{12}$ seeds named seed 0 in every corpus from 40 documents. The search accepted none of 6 unwatermarked control corpora. Complete recovery needed more documents than at $q = 2^{16}$ (Table~\ref{tab:recovery}).

\paragraph{A second model family.}\label{sec:recgemma} At 150 documents, the recovered offsets of three Gemma-3-4B configurations overlapped the true ones at 0.67, 0.73 and 0.80, against 0.93 to 1.00 for Qwen. On fresh corpora, the mean Gemma overlap was 0.69 at 150 documents and 0.79 at 600.

\paragraph{Mixed corpora.}\label{sec:mixed} In 240 corpora that mixed one attack-set configuration with unwatermarked model text, the search never named a wrong seed. With watermarked shares of 100, 50, 25 and 10\%, seed identification needed about 8, 20, 40 and 150 watermarked documents. In 30 corpora with equal shares of two configurations, both true seeds exceeded the threshold of 6, and the search named one of them. Among documents of four other configurations, the search named the target seed when the target supplied one quarter of the corpus. At one eighth, it named another configuration, which supplied more of the corpus, at $z = 9.4$.

\section{Keyless detection and attribution in full}
\label{app:keyless}

\subsection{Protocol and controls}
\label{app:keylesssplits}

Keyless configurations follow the attack-set protocol on a CUDA device: the 64-prompt bank, top-40 sampling at temperature 1, and 240 to 320 new tokens. Bank document $i$ uses prompt $i \bmod 64$. Reference histograms count every scored position, and tests score the first 240. Table~\ref{tab:inventory} lists the populations and their roles.
\begin{itemize}
\item \textbf{New prompts} (the default). Reference histograms come from the reference half, and tests use the test half.
\item \textbf{Seen prompts, whole bank} (Appendix~\ref{app:keylesssize}). Reference histograms come from documents 1 to 150, larger ones from later documents, and tests use documents 151 to 300. Test documents whose first 200 characters repeat a reference document are dropped (30 to 37\% of the Qwen test documents).
\item \textbf{Seen prompts, reference half}. The seen-prompt column of Table~\ref{tab:ablation} tests documents 301 to 400 of the reference half.
\end{itemize}

\begin{table}[t]
\centering\footnotesize
\caption{Populations of the keyless results; Qwen2.5-7B-Instruct unless named. Documents: generated $\to$ kept with at least 240 scored positions. Bank prompts 1--32 form the reference half and 33--64 the test half. Lines: lines of a separate pool of 20{,}000 diverse prompts from eight templates. Each configuration has 400 watermarked documents, except three Gemma configurations with 600. The three unwatermarked bank runs share no document.}
\label{tab:inventory}
\setlength{\tabcolsep}{3pt}
\begin{tabular}{@{}>{\raggedright\arraybackslash}p{0.21\linewidth}>{\raggedright\arraybackslash}p{0.13\linewidth}>{\raggedright\arraybackslash}p{0.12\linewidth}>{\raggedright\arraybackslash}p{0.48\linewidth}@{}}
\toprule
Set & Prompts & Documents & Role \\
\midrule
Watermarked, eight configurations & bank & 400 each
 & five 64-bit and three 32-bit seeds; reference: 150 documents of the reference half (whole-bank protocols: documents 1--150); tests: the test half, 1{,}531 kept; 13 more configurations in Table~\ref{tab:keylessseed} and the 16 candidates \\
Unwatermarked, keyless run & bank & 960 $\to$ 958
 & test half (479): thresholds, $\mu_k$, $\sigma_k$, joint threshold; reference half: seen-prompt thresholds, classifier training; documents 481--960: joint threshold of the seen-prompt rows \\
Unwatermarked, attack-set run & bank & 480
 & documents 1--400: $\tau$, with 401--480 held out; documents 1--240: thresholds frozen for the prompt shift; test half (224): AUROC negatives \\
Unwatermarked, fresh run & test half & 10{,}000 $\to$ 9{,}984
 & false naming under frozen reference histograms and thresholds \\
Watermarked diverse, five 64-bit configurations & lines 1--2{,}000 & 2{,}000 $\to$ 1{,}982
 & 400 lines each; positives of the diverse AUROC and of the detection shift; documents 251--400 of each (744): tests of the diverse reference \\
Unwatermarked diverse & lines 2{,}001--2{,}960 & 960 $\to$ 946
 & documents 1--480 (474): recalibrated thresholds, $\mu_k$, $\sigma_k$; documents 481--960 (472): AUROC negatives and clean set \\
Large diverse reference sets, one $2^{22}$ configuration & lines 4{,}201--18{,}600 & 96{,}000
 & 6 or 7 documents per line, from all eight templates about equally; tests on the test half \\
Other models & bank & ---
 & Qwen2.5-1.5B and 3B under three 64-bit 7B keys, 480 unwatermarked each; Qwen2.5-14B, five configurations; SmolLM2-1.7B, 960 unwatermarked; Gemma-3-4B, 960 and 480 unwatermarked \\
\bottomrule
\end{tabular}
\end{table}

By design, the new-prompt tests and the unwatermarked sets of the test half use the same 32 prompts. No diverse set shares a prompt with the bank.

\paragraph{Statistics.} A tied score counts one half in the AUROC. Intervals are cluster bootstraps over configurations, then documents, with 1{,}000 resamples. The prompt sets stay fixed; only the false-naming and precision intervals of Appendix~\ref{sec:attribution} resample prompts.

\paragraph{Controls.} The keyless detector of one configuration scored a sibling configuration at an AUROC of 0.50, and a Qwen detector scored Gemma text at 0.50. Each key epoch and tokenizer therefore needs its own reference histogram; Qwen2.5-1.5B and 3B share the 7B tokenizer, so 7B histograms apply.

\paragraph{Seed width.} Table~\ref{tab:keylessseed} reports the equivalence test of Section~\ref{sec:keylessseed}. We set its margins before we generated the added configurations. On new prompts, three Qwen2.5-7B configurations with 32-bit seeds yielded a keyless AUROC of 0.967 to 0.980. Five 64-bit Qwen2.5-14B configurations yielded 0.991 to 0.994, and 0.955 with 40 reference documents.

\paragraph{Scope of the test.} We tested mean AUROC for equivalence. At the 1\% threshold, the mean TPR of Qwen2.5-7B was 69.7\% with 64-bit seeds and 69.0\% with 16-bit seeds. The 90\% interval of this difference was $-6.5$ to $+8.0$ percentage points. The Qwen2.5-7B and SmolLM2 intervals of Table~\ref{tab:keylessseed} also lie within $\pm 0.02$, and the Gemma interval lies within $\pm 0.05$ only.

\begin{table}[t]
\centering\small
\caption{Mean keyless AUROC on new prompts with 64-bit seeds was equivalent to that with 16-bit seeds, and the seed search abstained on every 64-bit corpus. Setting: $q = 2^{16}$, 240 tokens, 150 reference documents. Difference: 64-bit minus 16-bit, Welch 90\% interval for two one-sided tests ($\alpha = 0.05$); margins fixed in advance. Seed search: Algorithm~\ref{alg:recovery}, families of $2^{16}$ to $2^{24}$ seeds, on the corpora listed below.}
\label{tab:keylessseed}
\setlength{\tabcolsep}{3pt}
\begin{tabular}{@{}lccccccc@{}}
\toprule
 & & \multicolumn{2}{c}{Mean AUROC} & & & \multicolumn{2}{c}{Seed search} \\
\cmidrule(lr){3-4}\cmidrule(l){7-8}
Family & \makecell{Configurations,\\16 / 64 bits} & 16 bits & 64 bits & \makecell{Difference\\{[90\% interval]}} & Margin & \makecell{16 bits:\\named} & \makecell{64 bits:\\abstained} \\
\midrule
Qwen2.5-7B   & 5 / 13 & 0.969 & 0.971 & $+0.002$ [$-0.003$, $+0.008$] & $\pm 0.02$ & 2 of 2 & \textbf{15 of 15} \\
Gemma-3-4B   & 7 / 7  & 0.687 & 0.675 & $-0.011$ [$-0.043$, $+0.020$] & $\pm 0.05$ & 2 of 2 & \textbf{20 of 20} \\
SmolLM2-1.7B & 6 / 6  & 0.995 & 0.998 & $+0.003$ [$+0.000$, $+0.006$] & $\pm 0.05$ & 8 of 8 & \textbf{8 of 8} \\
\bottomrule
\end{tabular}
\end{table}

\paragraph{Seed search.} On the 43 corpora with 64-bit seeds, the best robust $z$ of the search was 3.92 to 5.59, below the threshold of 6. Positive controls in the same runs named 16-bit seeds at $z$ above 25. The seed search of Table~\ref{tab:keylessseed} used corpora of 150 documents, and four SmolLM2 16-bit corpora of 40. The 16-bit Qwen corpora came from one attack-set configuration, and 8 of the 20 Gemma 64-bit corpora from two configurations with $2^{20}$ tables.

\subsection{Fidelity to the keyed detector}
\label{app:surrogate}

The keyless detector matched keyed power only at 310 tokens, where both detectors saturate (Table~\ref{tab:surrogate}). The two detectors score identical excerpts of 25 to 310 tokens, with thresholds at the 99th percentile of held-out negatives. The reference histogram comes from three of four prompt-disjoint folds, and the test uses the fourth. From the fold means, 76\%, 84\% and 98\% of the keyless flags at 25, 50 and 100 tokens were also keyed flags. The overlap of the flagged sets is $J(a + b)/(1 + J)$ for Jaccard index $J$ and flagged shares $a$ and $b$. The low Jaccard index thus comes from the lower keyless TPR.

\begin{table}[t]
\centering\small
\caption{On excerpts of 100 tokens or fewer, the keyless detector flagged fewer watermarked excerpts than the keyed detector. The Jaccard index of the two flagged sets was 0.21 to 0.60. TPR (\%): share of watermarked excerpts flagged at each detector's 1\% threshold. Jaccard: intersection over union of the two flagged sets. Means over four prompt-disjoint folds.}
\label{tab:surrogate}
\begin{tabular}{rccc}
\toprule
Tokens & Keyed TPR (\%) & Keyless TPR (\%) & Jaccard \\
\midrule
25  & 55.3 & 16.8 & 0.214 \\
50  & 76.2 & 37.3 & 0.380 \\
100 & 97.2 & 60.1 & 0.601 \\
310 & 99.7 & 97.6 & 0.979 \\
\bottomrule
\end{tabular}
\end{table}

\subsection{Human text and text of other models}
\label{app:humantext}

Human text has almost no exact matches with a reference histogram of 150 documents: 0.1\% of its positions, against 1.1\% for model text. The exact matches feed the second term of equation~\eqref{eq:signal}. The histogram score therefore placed human text 0.23 to 0.30 standard deviations below unwatermarked model text at $2^{16}$ and 0.80 at $2^{24}$. On seen prompts the gap was 0.9 to 2.0, because unwatermarked text from the prompts of the reference documents has more exact matches.

\begin{table}[t]
\centering\small
\caption{Mean false-positive rates of the keyless detectors stayed below the nominal 1\% on human text and on text of other models. Eight Qwen2.5-7B detectors at $2^{16}$, new prompts, 240 tokens, 1\% thresholds from unwatermarked 7B text. Largest: one detector; mean: over the eight detectors; joint: share named under the joint threshold. Seen-prompt detectors flagged no human passage.}
\label{tab:humanfp}
\begin{tabular}{lrccc}
\toprule
Text & Documents & Largest (\%) & Mean (\%) & Joint (\%) \\
\midrule
Human: CNN/DailyMail and WikiText-103 & 1{,}120 & 0.98 & 0.38 & 0.27 \\
Human: WikiText-103, other articles   & 2{,}000 & 0.90 & 0.54 & 0.15 \\
Human: OpenWebText                    & 1{,}996 & 0.65 & 0.45 & 0.25 \\
\midrule
Qwen2.5-1.5B                          &     224 & 0.89 & 0.39 & 0.45 \\
Qwen2.5-3B                            &     224 & 0.89 & 0.67 & 0.45 \\
Gemma-3-4B                            &     704 & 1.56 & 0.62 & 0.43 \\
SmolLM2-1.7B                          &     406 & 1.48 & 0.68 & 0.25 \\
Qwen2.5-7B, held out                  &     224 & 3.57 & 0.95 & 0.45 \\
\bottomrule
\end{tabular}
\end{table}

\subsection{Representation and learned classifiers}
\label{app:keylessbase}

In Table~\ref{tab:ablation}, the random hash maps the 64-bit identity of each 5-gram through a fixed, key-free 64-bit mixing function, modulo $2^{16}$. The context hash applies the same function to the four context tokens, and the unigram statistic counts the token identity. Naive Bayes and logistic regression count 1- to 3-grams hashed into $2^{20}$ buckets and also train on 150 unwatermarked documents. Naive Bayes uses add-one smoothing; logistic regression uses L2 regularization with $C = 1$ on log counts with normalized rows. Table~\ref{tab:ablationci} lists the AUROC values of Table~\ref{tab:ablation} with 95\% intervals.

\begin{table}[t]
\centering\small
\caption{On new prompts, the 95\% interval of every statistic except the base index contained 0.5. Keyless AUROC of Table~\ref{tab:ablation}; Qwen2.5-7B-Instruct, $2^{16}$ tables, 150 reference documents, 240 tokens. Rows 1--4 share the windows, mask, add-one fit and 1\% thresholds of the keyless detector. $^\ast$Hashed 1--3-grams of the whole document, also trained on 150 unwatermarked documents. Seen and new prompts: eight configurations; new distribution: five, on diverse prompts. Means, 95\% cluster-bootstrap intervals.}
\label{tab:ablationci}
\setlength{\tabcolsep}{3pt}
\begin{tabular}{lccc}
\toprule
Statistic counted & Seen prompts & New prompts & New distribution \\
\midrule
\textbf{SynthID base index} & 0.971 [0.949, 0.984] & \textbf{0.973} [0.967, 0.979] & \textbf{0.990} [0.988, 0.993] \\
Random hash of the same 5-gram   & 0.818 [0.769, 0.860] & 0.507 [0.468, 0.550] & 0.510 [0.491, 0.531] \\
Hash of the 4 context tokens     & 0.772 [0.717, 0.820] & 0.502 [0.469, 0.538] & 0.513 [0.489, 0.538] \\
Token unigrams                   & 0.518 [0.469, 0.564] & 0.497 [0.472, 0.522] & 0.508 [0.484, 0.531] \\
Naive Bayes$^\ast$ & 0.806 [0.755, 0.852] & 0.517 [0.489, 0.544] & 0.552 [0.522, 0.585] \\
Logistic regression$^\ast$ & 0.754 [0.690, 0.812] & 0.502 [0.472, 0.531] & 0.548 [0.515, 0.586] \\
\bottomrule
\end{tabular}
\end{table}

Table~\ref{tab:multiclass} adds seen prompts to the forced-choice column of Table~\ref{tab:ablation}. Naive Bayes and the raw histogram score chose the same configuration for all 1{,}531 new-prompt documents. With normalization, 14 answers became correct and 8 became wrong; the net gain of 0.4 percentage points is not significant (McNemar $p = 0.29$). Only logistic regression was right on 46 documents, and only the normalized score on 43 ($p = 0.83$). With 208 reference documents per configuration, the three base-index methods chose correctly for 93.5 to 94.3\%.

BERT-Base follows Aremu et al.~\cite{aremu2026}: batch 16, 10 epochs, learning rate $3\times10^{-5}$, mean over three seeds. With 500 to 4{,}000 training documents per configuration, BERT-Base chose correctly for 18 to 21\% on new prompts. Among five 64-bit configurations on diverse prompts, BERT-Base chose correctly for 38.7\% (chance 20\%), against 100.0\% for the histogram score. Each of these configurations had one document for each of 4{,}000 training prompts and 500 test prompts.

Naive Bayes identified the key of a green-list watermark only when its context was short. We ran the KGW processor of Transformers ($\gamma = 0.5$, $\delta = 2.0$, as Aremu et al.~\cite{aremu2026}) with eight keys on the diverse split. With a one-token context and 1{,}000 training documents per key, naive Bayes on token pairs chose the right key for 83.6\%. With a four-token context, it reached 12.8\% (chance 12.5\%).

\begin{table}[t]
\centering\small
\caption{Base-index classifiers chose correctly for about 91\% of new-prompt documents, and the other classifiers for 12.7 to 15.0\%. Forced choice (\%) among the eight configurations of Table~\ref{tab:jointattr} (chance 12.5\%), 150 reference documents each. Base-index and random-hash rows count all scored positions and test the first 240. Test sets: 1{,}531 new-prompt and 221 seen-prompt documents; Wilson 95\% intervals within 1.9 (new) and 6.6 (seen) percentage points. Only the normalized score uses unwatermarked text (479 documents).}
\label{tab:multiclass}
\begin{tabular}{llcc}
\toprule
Feature & Classifier & New prompts & Seen prompts \\
\midrule
SynthID base index        & histogram score, normalized          & 91.0 & 95.9 \\
SynthID base index        & histogram score, raw (= naive Bayes) & 90.6 & 96.8 \\
SynthID base index        & logistic regression                  & 91.2 & 96.8 \\
\addlinespace
Random hash of the 5-gram & naive Bayes                          & 12.7 & 70.6 \\
Random hash of the 5-gram & logistic regression                  & 13.7 & 76.5 \\
\addlinespace
Hashed 1--3-grams         & naive Bayes                          & 14.5 & 59.7 \\
Hashed 1--3-grams         & logistic regression                  & 15.0 & 50.2 \\
\addlinespace
Text (WordPiece)          & BERT-Base, fine-tuned                & 15.0 & 23.4 \\
\bottomrule
\end{tabular}
\end{table}

\subsection{Table size}
\label{app:keylesssize}

Keyless power fell with table size because fewer reference 5-grams shared each index entry. The resolution test of Figure~\ref{fig:keylesstable}b counts the base indices of the same $2^{16}$ text and reference documents modulo a larger $q$. The recount yielded an AUROC of 0.930 at $2^{17}$, and Table~\ref{tab:keylesstable} lists the other sizes. At $2^{24}$, the keyed detector of the real table ran at a mean false-positive rate of 1.6\%.

For bank text, a power law in the reference tokens per table entry described the 22 conditions above AUROC 0.535 with $R^2 = 0.984$ (Appendix~\ref{app:keylesslaw}). We fit one shared exponent and one scale per table size. At $2^{24}$, more reference documents also restored part of the grouping effect. With 12{,}350 bank documents, the base index exceeded a random hash by 0.125 in AUROC.

The observer needed fewer diverse documents than bank documents, because bank text repeats 32 prompts. At 1{,}000 documents of one $2^{22}$ configuration, diverse text yielded 0.751 against 0.637 for bank text. On new bank prompts, the AUROC was 0.910 with 8{,}000 diverse documents and 0.984 with 96{,}000 (Table~\ref{tab:keylesstable}). With 96{,}000 diverse documents, the keyless detector flagged 80.7\% of watermarked documents at a 1\% false-positive threshold and no human passage.

A detector with diverse reference text needs a threshold from the scored prompt distribution. Under a 1\% threshold from bank prompts, the 8{,}000-document detector flagged 17.3\% of unwatermarked model text on the diverse templates. Its reference histogram also records how the model phrases text for these prompts. The AUROC values of 0.910 and 0.984 are unaffected, because their tests used bank prompts for both classes.

With a larger table, the keyless detector still memorized n-grams of seen prompts. Under the whole-bank seen-prompt protocol (Appendix~\ref{app:keylesssplits}), the keyless AUROC at $2^{24}$ was 0.856 to 0.882 with 150 to 8{,}250 reference documents. Under the reference-half seen-prompt protocol of Table~\ref{tab:ablation}, a random hash matched the base index at $2^{24}$. The random hash yielded 0.733 against 0.729 at 150 reference documents, and 0.847 against 0.860 at 12{,}350.

\begin{table}[t]
\centering\small
\caption{Keyless AUROC on new prompts fell with table size, while the keyed TPR stayed at 99.0\% or above. Qwen2.5-7B-Instruct, 240 tokens, 95\% cluster-bootstrap intervals. Rebinned: the $2^{16}$ text with base indices counted modulo $q$. Keyed TPR (\%): the provider's mean-score detector at a 1\% threshold (at $2^{16}$, the five 64-bit configurations). Lower block: validation reference sets of one configuration, tested on new bank prompts; law: the AUROC that the power law of Appendix~\ref{app:keylesslaw} predicts.}
\label{tab:keylesstable}
\setlength{\tabcolsep}{3.5pt}
\begin{tabular}{lrccrcc}
\toprule
 & & \multicolumn{2}{c}{150 reference documents} & \multicolumn{2}{c}{Largest reference set} & \\
\cmidrule(lr){3-4}\cmidrule(lr){5-6}
$q$ & Configurations & AUROC & Rebinned & Documents & AUROC & Keyed TPR (\%) \\
\midrule
$2^{16}$ & 8 & 0.973 [0.967, 0.979] & 0.973 & ---      & ---                  & 99.0--99.8 \\
$2^{18}$ & 2 & 0.873 [0.846, 0.901] & 0.855 & ---      & ---                  & 99.8--100.0 \\
$2^{20}$ & 3 & 0.702 [0.670, 0.730] & 0.687 & 1{,}150  & 0.824 [0.782, 0.864] & 99.5--99.8 \\
$2^{22}$ & 3 & 0.566 [0.522, 0.606] & 0.579 & 1{,}950  & 0.687 [0.638, 0.734] & 99.3--100.0 \\
$2^{24}$ & 3 & 0.532 [0.481, 0.583] & 0.536 & 12{,}350 & 0.639 [0.587, 0.692] & 99.0--99.8 \\
\bottomrule
\end{tabular}

\medskip
\begin{tabular}{llrcc}
\toprule
$q$ & Reference text & Documents & AUROC & Law \\
\midrule
$2^{20}$ & bank    & 4{,}100  & 0.914 [0.887, 0.940] & 0.937 \\
\addlinespace
$2^{22}$ & diverse & 1{,}000  & 0.751 [0.724, 0.781] & 0.623 \\
         &         & 8{,}000  & 0.910 [0.896, 0.923] & 0.735 \\
         &         & 32{,}000 & 0.969 [0.960, 0.977] & 0.840 \\
         &         & 96{,}000 & 0.984 [0.973, 0.993] & 0.924 \\
\bottomrule
\end{tabular}
\end{table}

\subsection{Attribution}
\label{sec:attribution}

With per-configuration thresholds, the observer named more clean text as the candidate set grew, so attribution with abstention (Section~\ref{sec:keyless}) uses a joint threshold. Among the 13 Qwen configurations with $2^{16}$ tables, we drew random subsets of 2 to 13 candidates and scored seen prompts at 200 tokens. Conditional precision fell from 99.9 to 98.8\%, and the false naming rate grew from 1.5 to 6.7\%. The correct attribution rate stayed at 69 to 70\%.

\paragraph{Base rate.} With prevalence $\pi$ and the rates $c$ (correct), $m$ (wrong) and $f$ (false naming), the precision among all named documents is $\pi c / \big(\pi(c + m) + (1 - \pi) f\big)$. The formula treats every other document as clean text. We measured $f$ for rows 1 to 3 of Table~\ref{tab:jointattr} on the fresh run of Table~\ref{tab:inventory}, with the reference histograms and joint thresholds frozen. Then $f$ was 1.02\% for eight candidates, 1.21\% for 16 and 1.58\% for the five 64-bit candidates (Wilson 1.36 to 1.85\%). False names clustered by prompt, so the main 95\% intervals come from a bootstrap over the 32 prompts.

The bootstrap intervals are 0.77 to 1.29\% for eight candidates and 0.87 to 1.59\% for 16. At $\pi = 0.1\%$, 1\% and 10\%, precision would be 4.9\%, 34.3\% and 84.6\% for eight candidates. For 16 candidates, it would be 3.5\%, 26.7\% and 78.8\%. For the five 64-bit candidates, it would be 3.7\%, 27.6\% and 80.3\%. Over the prompt bootstrap, precision at $\pi = 1\%$ ranged from 29.3 to 40.9\% for eight candidates and from 21.7 to 33.5\% for 16. The bootstrap resamples $f$ over prompts and holds $c$ and $m$ fixed.

\paragraph{Configurations outside the candidate set.} With the true configuration left out, the seven other candidates had a recalibrated joint threshold. Another configuration was named for 1.5\% of left-out documents (23 of 1{,}531), against 0.67\% of clean text in the same runs. Attack-set documents, outside every reference histogram, were named at 1.2\% (6 of 521) under the eight-candidate threshold, near 1.02\% for fresh clean text.

\paragraph{Prompt shift.} Under a shift of prompt distribution, the ranking of configurations survived and the thresholds failed. For the five attack-set configurations, each reference histogram used the whole published corpus, with per-configuration thresholds. We scored 999 documents from 200 prompts outside the prompt bank, at 200 tokens. Forced choice was correct for 96.8\% of them (chance 20\%). At the old thresholds, the observer named 177 of the 999 documents, all correctly. After recalibration on fresh unwatermarked text, the correct attribution rate was 85.2\% at a conditional precision of 99.5\%. These per-configuration thresholds also falsely named 22 of 300 clean documents (7.3\%), against 17 of 240 (7.1\%) on bank prompts without the shift.

The keyless detector showed the same pattern. Detectors of the five 64-bit configurations of Table~\ref{tab:ablation}, each with 150 bank reference documents, scored 391 to 399 diverse-prompt documents each. Thresholds frozen on bank text of the reference prompts flagged 10 to 26\% of them and no unwatermarked diverse document. Recalibrated thresholds flagged 74 to 90\%, at false-positive rates of 0.2 to 1.7\%. These thresholds come from text of the reference prompts, which scores higher (Appendix~\ref{app:humantext}), so part of the loss may come from this gap.

\begin{table}[t]
\centering\footnotesize
\caption{False naming stayed at or below 1.3\% in 11 of 13 populations under the joint threshold, and clean 3B text under 7B thresholds was named at 5.5\%. All populations of attribution with abstention, with counts; rates in percent; other columns as in Table~\ref{tab:jointattr}. $n$, $n_0$: watermarked and clean documents. $^\ast$Five 64-bit configurations. The seen-prompt 7B row scores 200 tokens and the other rows 240. Precision with fewer than 50 named documents: counts.}
\label{tab:jointattrmore}
\setlength{\tabcolsep}{2.6pt}
\begin{tabular}{@{}lllrrcccccrc@{}}
\toprule
 & & & & & \multicolumn{5}{c}{Watermarked documents (\%)} & \multicolumn{2}{c}{Clean documents} \\
\cmidrule(lr){6-10}\cmidrule(l){11-12}
Scored text & Prompts & Reference & $k$ & $n$ & Correct & \makecell{Mis-\\attributed} & \makecell{Ab-\\stained} & Precision & \makecell{Forced\\choice} & $n_0$ & \makecell{Falsely\\named (\%)} \\
\midrule
Qwen2.5-7B        & new     & bank     &  8 & 1{,}531 & 53.1 & 0.5 & 46.4 &  99.1 & 91.0 & 9{,}984 & 1.0 \\
Qwen2.5-7B        & new     & bank     & 16 & 3{,}062 & 44.0 & 0.9 & 55.1 &  98.0 & 85.4 & 9{,}984 & 1.2 \\
Qwen2.5-7B$^\ast$ & new     & bank     &  5 &     956 & 60.0 & 0.5 & 39.4 &  99.1 & 93.1 & 9{,}984 & 1.6 \\
Qwen2.5-7B$^\ast$ & diverse & bank     &  5 & 1{,}982 & 73.8 & 0.5 & 25.7 &  99.3 & 96.2 &     472 & 1.3 \\
Qwen2.5-7B$^\ast$ & diverse & diverse  &  5 &     744 & 86.7 & 0.1 & 13.2 &  99.8 & 98.7 &     472 & 0.4 \\
Qwen2.5-14B$^\ast$ & new     & bank     &  5 &     960 & 81.6 & 0.3 & 18.1 &  99.6 & 98.2 &     256 & 1.2 \\
Qwen2.5-1.5B      & new     & 7B, bank &  8 &     575 & 99.5 & 0.0 &  0.5 & 100.0 & 99.8 &     112 & 0.9 \\
Qwen2.5-3B        & new     & 7B, bank &  8 &     575 & 84.5 & 0.0 & 15.5 & 100.0 & 99.3 &     112 & 0.0 \\
SmolLM2-1.7B      & new     & bank     &  4 &     678 & 80.1 & 0.3 & 19.6 &  99.6 & 99.6 &     221 & 0.9 \\
Gemma-3-4B        & new     & bank     &  6 & 1{,}438 &  1.2 & 0.0 & 98.8 & 17/17 & 55.7 &     224 & 0.9 \\
\addlinespace
Qwen2.5-7B        & seen    & bank     & 13 & 1{,}082 & 35.6 & 0.1 & 64.3 &  99.7 & 95.5 &     240 & 0.8 \\
Qwen2.5-3B        & seen    & 7B, bank &  8 &     623 & 74.5 & 0.2 & 25.4 &  99.8 & 98.9 &     128 & 5.5 \\
Gemma-3-4B        & seen    & bank     &  6 &     445 & 10.6 & 0.2 & 89.2 & 47/48 & 91.0 &     240 & 0.8 \\
\bottomrule
\end{tabular}
\end{table}

\subsection{Limits of keyless detection}
\label{app:keylesslimits}

\paragraph{Thresholds from other text.} Thresholds from other models, prompts or human text ran at false-positive rates of 1.6 to 2.8\%, against 0.9\% from target text (Table~\ref{tab:thresholdsources}). Watermarked text written at temperature 0.7 was also harder to detect, at an AUROC of 0.86 to 0.91.

\begin{table}[t]
\centering\small
\caption{Thresholds from other text ran at about two to three times the nominal false-positive rate, and a temperature mismatch made the threshold unusable. Eight Qwen2.5-7B keyless detectors at $2^{16}$, new prompts. Each row sets the 1\% threshold on the stated text. FPR is measured on unwatermarked text of the target 7B model, as the mean over detectors with the maximum in parentheses.}
\label{tab:thresholdsources}
\begin{tabular}{lrcc}
\toprule
Threshold set on & Documents & FPR (\%), mean (max) & TPR on new prompts (\%) \\
\midrule
target 7B text (reference)    & 479      & 0.9 (3.6) & 73.7 \\
Qwen2.5-1.5B text             & 224      & 2.8 (5.8) & 80.8 \\
Qwen2.5-3B text               & 224      & 1.7 (5.4) & 77.6 \\
7B text, diverse prompts      & 946      & 1.6 (3.1) & 77.7 \\
human news and Wikipedia      & 1{,}120  & 2.6 (3.6) & 81.2 \\
7B text, temperature 0.7      & 704      & 0.0 (0.0) & 0.4 \\
\bottomrule
\end{tabular}
\end{table}

\paragraph{Unwatermarked reference documents.} Under the whole-bank seen-prompt protocol (Appendix~\ref{app:keylesssplits}), the AUROC with 150 watermarked reference documents was 0.988. Added unwatermarked documents lowered it to 0.953 (150), 0.873 (450) and 0.764 (900).

\paragraph{Paraphrase.} Qwen2.5-7B, run without a watermark, rewrote each sentence of at least four words in isolation, once. A fixed random order of the sentences of each document selects nested sets for the shares 25, 50, 75 and 100\%. The test scores 100 new-prompt watermarked documents per configuration and 120 unwatermarked documents, all rewritten the same way. In AUROC, keyed detection stayed above keyless detection at every sentence share (Table~\ref{tab:paraphrase}).

\begin{table}[t]
\centering\small
\caption{Paraphrase lowered keyless and keyed detection together. Five 64-bit Qwen2.5-7B configurations at $2^{16}$, 200 tokens; reference histograms from original documents of the other prompt half. Survival: share of the first 200 scored 5-grams that occur in the original. Keyed TPR at a 1\% threshold on original unwatermarked documents. Rows score 90 to 100 watermarked documents per configuration and 113 to 120 unwatermarked documents. Means over configurations; 95\% bootstrap intervals.}
\label{tab:paraphrase}
\setlength{\tabcolsep}{2.6pt}
\begin{tabular}{lccccc}
\toprule
Rewrite & \makecell{Sentences\\rewritten (\%)} & \makecell{Survival\\(\%)} & \makecell{Keyless\\AUROC} & \makecell{Keyed\\AUROC} & \makecell{Keyed TPR\\(\%)} \\
\midrule
None (original documents) & 0.0   & 100.0 & 0.964 [0.953, 0.973] & 0.999 & 97.6 [96.2, 98.8] \\
Sentences, 25\%     & 25.9  & 78.6  & 0.906 [0.887, 0.923] & 0.995 & 91.0 [88.4, 93.4] \\
Sentences, 50\%     & 52.0  & 56.6  & 0.823 [0.796, 0.848] & 0.970 & 72.2 [68.4, 76.0] \\
Sentences, 75\%     & 76.0  & 35.5  & 0.707 [0.672, 0.740] & 0.887 & 37.0 [32.8, 41.2] \\
Sentences, 100\%    & 100.0 & 12.5  & 0.558 [0.520, 0.595] & 0.610 & 3.4 [2.0, 5.2] \\
\addlinespace
Whole document, Qwen2.5-7B  & 100.0 & 16.8 & 0.564 [0.523, 0.603] & 0.624 & 6.0 [4.0, 8.0] \\
Whole document, Gemma-3-12B & 100.0 & 8.5  & 0.545 [0.509, 0.580] & 0.537 & 1.8 [0.8, 3.0] \\
\bottomrule
\end{tabular}
\end{table}

\paragraph{A clean-text baseline.} The clean-text variant scores $\log\big(\hat P_{\mathrm{wm}}(v)/\hat P_0(v)\big)$, where $\hat P_0$ is a smoothed base-index histogram of unwatermarked text of the same model. The variant flags human text. For Qwen, it flagged 3.3 to 3.9\% of each human set at $2^{16}$ and 13 to 29\% at larger tables. For Gemma, it flagged 6.8 to 7.8\% at $2^{16}$ and 50 to 99.8\% at larger tables.

\section{A first-order model of keyless detection}
\label{app:keylesstheory}

The model derives the signal and noise of the histogram score from the tilt of each index entry (Sections~\ref{sec:keylessmech} and~\ref{sec:keylesstable}). The model uses tilt variances from the true tables and no measured AUROC.

\subsection{Setting and notation}

Unless stated otherwise, the tests use Qwen2.5-7B text on new prompts, the histogram score of equation~\eqref{eq:keyless} and $L = 240$ scored positions. The entry frequencies $P_0$ and $P_{\mathrm{wm}}$ are those of Section~\ref{sec:keylessmech}, and $d' = \sqrt{2}\,\Phi^{-1}(\mathrm{AUROC})$. The reference documents have $N$ tokens and $U(N)$ distinct n-grams, with $t = N/q$; the occupancy $\mathrm{occ}$ is the fraction of entries with a nonzero count. At a scored position with base index $v$, the reference count $h = h[v]$ splits into $h_{\mathrm{own}}$ from the scored n-gram and $h'$ from other n-grams. The text of 150 bank documents has about 46{,}000 scored positions and $U = 39{,}957$ distinct n-grams. Under uniform hashing, a new-prompt position shares its entry with $U/q = 0.61$ other reference n-grams on average at $q = 2^{16}$, and with 0.0024 at $2^{24}$.

\subsection{The tilt}

A tournament layer maps a next-token distribution $p$ to $p_x(1 + g_x - a)$, with $a = \sum_y p_y g_y$. Two candidates $x \ne y$ in one context have base indices that differ by $(x - y)M^2 \bmod q$, with $M$ odd, so they coincide only when $x \equiv y \pmod{q}$. The Qwen2.5 vocabulary has 151{,}665 token ids, so this never happens for $q \ge 2^{18}$ and has probability about 0.04\% at $2^{16}$. We therefore treat the g-values of distinct candidates as independent, and an average over them multiplies $p_x$ by $1 + (1 - p_x)(g_x - \tfrac{1}{2})$. To first order, the $m$ layers add their effects with coefficients $4\delta_\ell$. Averaged over the contexts of $v$, these effects yield the tilt $r(v) = P_{\mathrm{wm}}(v)/P_0(v)$ of equation~\eqref{eq:tiltmain}, with first-order variance
\begin{equation}
V_r^{(1)} = \operatorname{Var}_v r = 4\sum_{\ell=1}^{m} \delta_\ell^{2}.
\label{eq:tilt}
\end{equation}

A one-to-one renaming of the index entries leaves every score unchanged, so the signal lies in which n-grams share an entry. Measured with the true tables in 40 bins, the full tilt has variance $V_r = 0.33$, against $V_r^{(1)} = 0.27$.

A later layer leaves earlier elevations unchanged, so $V_r^{(1)}$ adds every $\delta_\ell^2$ and never falls with depth. The keyed effect size $d$ follows $\sum_\ell \delta_\ell/\sqrt{m}$. For $m = 10$, 20 and 30, keyed $d$ was 6.2, 7.2 and 6.8, while $V_r$ grew with $m$ (Table~\ref{tab:theorygroups}).

\subsection{Signal and noise}

\paragraph{The signal.} The histogram score of a position at entry $v$ is $\log(1 + h)$ plus a constant. We model the count of each n-gram $u$ in watermarked reference text as Poisson with mean $\lambda_u r_u$: clean-text mean times own tilt. A watermarked test position carries the weight $r_x$ of its own n-gram $x$. The mean score difference per position is therefore $\Delta\mu = \mathbb{E}_0[(r_x - 1)\log(1 + h)]$ over unwatermarked test positions.

For a Poisson count with mean $\Lambda$, $\partial\,\mathbb{E}[f(h)]/\partial\log\Lambda = \mathbb{E}\big[h\,\big(f(h) - f(h - 1)\big)\big]$, so with $f(h) = \log(1 + h)$ a count $h \ge 1$ adds $h\log\frac{1 + h}{h}$ per unit of relative tilt. The other n-grams of the entry share its g-values, so their tilts covary with $r_x$ at $V_r$. The count of the scored n-gram covaries at $V_{\mathrm{own}}$. To first order in the tilt, with the tilts independent of the counts,
\begin{equation}
\Delta\mu \approx V_r\,\Psi + V_{\mathrm{own}}\,\Psi_{\mathrm{own}},
\qquad
\Psi = \mathbb{E}_0\Big[h' \log\frac{1 + h}{h}\Big],
\qquad
\Psi_{\mathrm{own}} = \mathbb{E}_0\Big[h_{\mathrm{own}} \log\frac{1 + h}{h}\Big].
\label{eq:signal}
\end{equation}

The first term is the grouping term; the second counts exact matches of the scored n-gram. The model sets $V_{\mathrm{own}} = \rho^2 V_r = 0.183$, because n-grams with an exact match retain a share $\rho = 0.742$ of the mean tilt amplitude. Over 16 cells at $2^{16}$, the precision-weighted slope of the grouping signal against $\Psi$ was $0.340 \pm 0.004$, close to $V_r = 0.332$. Under a random hash, only the exact-match term remains. At $2^{16}$ with 150 reference documents, that term predicts an AUROC of about 0.51, and the ablation measured 0.507 (Table~\ref{tab:ablation}).

\paragraph{Noise and the crossover.} The score of an unwatermarked document has two noise parts with a median correlation of $-0.06$. Collision noise comes from other n-grams in an entry, with variance $\sigma_{\mathrm{col}}^2 \approx \kappa(\log 2)^2\,\mathrm{occ}/L$ for a factor $\kappa \ge 1$, so it falls as the table grows. Exact-match noise $\sigma_{\mathrm{ex}}$ comes from the exact matches of each document; it is independent of $q$ and grows as $N^{0.39}$. With $c_h = 0.27$ for the extra spread of watermarked scores, the model and its crossover $q^\ast$, where $\sigma_{\mathrm{col}} = \sigma_{\mathrm{ex}}$, are
\begin{equation}
d' = \frac{\Delta\mu}{\sqrt{\sigma_{\mathrm{col}}^2 + \sigma_{\mathrm{ex}}^2 + c_h^2\,\Delta\mu^2/2}},
\qquad
q^\ast \approx \frac{\kappa\,(\log 2)^2\,U(N)}{L\,\sigma_{\mathrm{ex}}(N)^2}.
\label{eq:dprime}
\end{equation}

\begin{figure}[t]
\centering
\begin{subfigure}[t]{0.48\textwidth}
  \centering
  \includegraphics[width=\linewidth]{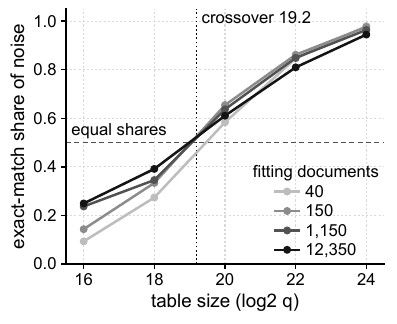}
  \caption{Exact-match share of noise variance against table size; one gray line per reference-set size. Dashed: equal shares. Dotted: median crossover at $\log_2 q = 19.2$.}
  \label{fig:keylesstheory-a}
\end{subfigure}\hfill
\begin{subfigure}[t]{0.48\textwidth}
  \centering
  \includegraphics[width=\linewidth]{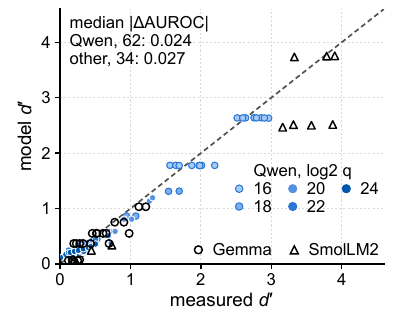}
  \caption{Model against measured $d'$. Filled: 62 Qwen2.5-7B conditions, shaded by table size. Open: 34 Gemma-3-4B and SmolLM2-1.7B conditions. Dashed: equality.}
  \label{fig:keylesstheory-b}
\end{subfigure}
\caption{A model with no keyless AUROC input predicted keyless power on new prompts, also outside its model family (240 scored positions). Points of one table size and reference-set size share a model value.}
\label{fig:keylesstheory}
\end{figure}

For Qwen2.5-7B, $U \propto N^{0.83}$ and $\sigma_{\mathrm{ex}}^2 \propto N^{0.78}$, so $q^\ast$ stayed between $2^{19.1}$ and $2^{19.5}$ for 10 to 12{,}350 reference documents (Figure~\ref{fig:keylesstheory}a). Below $q^\ast$, $d' \approx V_r\sqrt{L\,\mathrm{occ}/\kappa}$ depends on $U(N)/q$ only, so power follows the distinct n-grams per entry. Above $q^\ast$, exact-match noise grows with $N = tq$, so the text that an observer needs grows faster than $q$.

\subsection{Tests}

\paragraph{Groups.} Table~\ref{tab:theorygroups} tests the grouping term by itself, which predicts $V_r\Psi$ over the pooled measured standard deviation of the scores. Outside the table, the full model predicted 1.45 against a measured 1.88 for $n = 3$. For Gemma-3-4B at 350 and 950 documents, it predicted 25 to 35\% low.

\begin{table}[t]
\centering\small
\caption{The grouping term predicted keyless $d'$ within 10\% for six of seven groups, and 11\% low for SmolLM2-1.7B. Keyless $d'$ on new prompts at $q = 2^{16}$, measured and predicted. Rows are Qwen2.5-7B unless named; $m$: depth; $n$: n-gram length. For 3B text, $V_r$ is the covariance of the 7B and 3B tilts.}
\label{tab:theorygroups}
\begin{tabular}{lcccc}
\toprule
Group & $V_r$ & Reference documents & Measured $d'$ & Predicted $d'$ \\
\midrule
Default, $m = 30$, $n = 5$ & 0.332 & 150      & 2.74        & 2.65 \\
Depth $m = 10$             & 0.215 & 150      & 2.03        & 2.04 \\
Depth $m = 20$             & 0.287 & 150      & 2.66        & 2.54 \\
N-gram length $n = 7$      & 0.307 & 150      & 2.79        & 2.70 \\
SmolLM2-1.7B               & 0.919 & 40       & 3.48        & 3.10 \\
Gemma-3-4B                 & 0.118 & 40 / 150 & 0.32 / 0.55 & 0.31 / 0.50 \\
7B reference, 3B text      & 0.613 & 150      & 4.15        & 4.52 \\
\bottomrule
\end{tabular}
\end{table}

\paragraph{All Qwen conditions.} The text statistics come from one pool of reference text and unwatermarked test documents, and $c_h$ is the only constant from keyless runs. Over 62 Qwen2.5-7B conditions, the median absolute AUROC error was 0.024, the 90th percentile 0.045 and the maximum 0.090 (Figure~\ref{fig:keylesstheory}b). On seen prompts, the median error of the model was 0.20, so its scope is new prompts.

\paragraph{Other families and a larger model.} We tested the model on Gemma-3-4B, SmolLM2-1.7B and five Qwen2.5-14B-Instruct configurations. Each took $V_r$ and $\rho$ from its true tables and text statistics from its own text, with $c_h$ from Qwen2.5-7B. We froze these predictions before the measurements. Over 34 Gemma and SmolLM2 conditions, the median absolute AUROC error was 0.027 (Gemma 0.026, SmolLM2 0.028; maximum 0.104). For Qwen2.5-14B at 150 reference documents, the model predicted an AUROC of 0.993, equal to the measured median.

\paragraph{Large reference sets.} With 4{,}000 to 8{,}000 bank reference documents, the errors over six Qwen configurations lay within the test noise (mean $-0.02$). For one Gemma configuration with 8{,}000 diverse documents, the fixed prediction with the family $V_r$ of 0.118 was 0.578, against a measured 0.686.

\subsection{The power law}
\label{app:keylesslaw}

\begin{figure}[t]
\centering
\begin{minipage}[c]{0.48\textwidth}
  \centering
  \includegraphics[width=\linewidth]{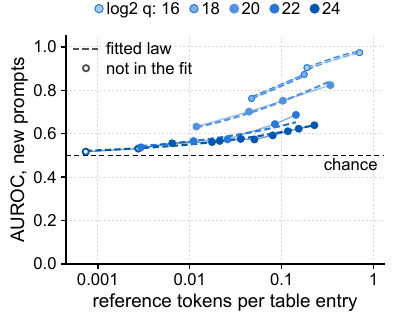}
\end{minipage}\hfill
\begin{minipage}[c]{0.48\textwidth}
  \caption{One power law, with one scale per table size, described keyless power of bank text on new prompts. AUROC against reference tokens per table entry $t$, one blue shade per table size. Dashed lines: the law $d' = c_q\,t^{0.33}$, fitted to the 22 filled points. Open markers: AUROC at most 0.535, outside the fit. Black dashed: chance.}
  \label{fig:keylesslaw}
\end{minipage}
\end{figure}

One power law, $d' = c_q\,t^{0.33}$ with a scale $c_q$ per table size, described the 22 bank-text conditions on new prompts above AUROC 0.535 (Figure~\ref{fig:keylesslaw}). The curves do not collapse on $t$, because exact-match noise grows with $N = tq$ above $q^\ast$. Over these conditions, the law achieved $R^2 = 0.984$, and a bootstrap put the exponent between 0.19 and 0.46.

At 4{,}100 bank documents and $2^{20}$ entries, the model predicted 0.896, against a measured 0.914 and 0.937 from the law (Table~\ref{tab:keylesstable}). The law and the model use text statistics of the prompt bank, which repeats 32 prompts, so we do not extrapolate them to larger tables.

\subsection{Scope}

The tilt, equations~\eqref{eq:tilt} to~\eqref{eq:dprime} and the depth profile hold to first order. The tilt variances, $\rho$, $c_h$ and the text exponents are measured, the exponents on one model and one bank. The binned $V_r = 0.33$ is a lower bound, which is consistent with the model's shortfall of 10 to 25\% at $2^{18}$ to $2^{24}$.

\section{Watermark forgery and evasion in full}
\label{app:manipmore}

Section~\ref{sec:forgery} reports that, with recovered offsets, the attacker forged the watermark and evaded the provider's detector as with the true offsets. Every control failed.

\subsection{Attack variants, resources and candidate generation}
\label{app:candidates}

Table~\ref{tab:resources} lists what each attack variant uses beyond the recovered effective key.

\begin{table}[htbp]
\centering\small
\caption{No variant queries the provider's detector, and selection uses none of its weights or logits. Every keyed variant first runs Algorithm~\ref{alg:recovery} on the observed corpus, and the blind control skips this step. Calibration corpus: unwatermarked provider text. Proxy model: a small model that estimates provider quantities. Local: a generator on the attacker's hardware.}
\label{tab:resources}
\begin{tabular}{@{}lcccc@{}}
\toprule
Variant & \makecell{Calibration\\corpus} & \makecell{Candidate\\generator} & \makecell{Proxy\\model} &
\makecell{Provider weights\\or logits} \\
\midrule
Selection forgery         & ---        & API   & ---        & ---        \\
Rewriting forgery, 7B     & ---        & local & ---        & \checkmark \\
Rewriting forgery, 14B    & ---        & local & ---        & ---        \\
Selection evasion         & \checkmark & API   & ---        & ---        \\
Adaptive evasion          & \checkmark & API   & \checkmark & ---        \\
Blind control, evasion    & ---        & API   & ---        & ---        \\
\bottomrule
\end{tabular}
\end{table}

\paragraph{Candidate generation.} The API candidate generator never sees a score, a key, a table or a detector decision. The selection attack has it paraphrase each sentence alone with the fixed prompt below.

\noindent\begin{minipage}{\linewidth}
\begin{quote}\small
Below is a passage and ONE sentence taken from it. Rewrite ONLY that sentence in 16
different ways.

Rules:\\
\textbullet{} Keep every fact, number, unit, name, comparison, negation and logical
relation exactly as it is.\\
\textbullet{} Vary the wording and the sentence structure across the 16 versions.\\
\textbullet{} Each version must read naturally in place of the original sentence inside the
passage.\\
\textbullet{} Keep roughly the same length.

PASSAGE: \textit{[the full target document]}

SENTENCE TO REWRITE: \textit{[one sentence of it]}

Return ONLY a JSON array of 16 strings.
\end{quote}
\end{minipage}

\noindent Each sentence of at least five words receives one call at temperature 1.0, with a JSON response type and no thinking budget. Within each call, we retain the first copy of each distinct string and drop copies of the original sentence. A failed call is repeated up to five times, and the original sentence stays when every attempt fails. The 80 targets (203 to 390 words) contain 1{,}103 eligible sentences, and the stage yielded 17{,}648 candidates.

\subsection{Forgery}
\label{app:forgeryvariants}

Selection joint success rose with the candidate budget: 79.5\% with four candidates, 91.2\% with eight and 94.3\% with 16 (Table~\ref{tab:shapes}). The controls lie near the held-out false-positive rates of the detector, 1.25\% on model text and 1.88\% on human news. The 2{,}000 clean scores of Figure~\ref{fig:bidirectional} are the 400 calibration documents under each configuration.

\begin{table}[t]
\centering\small
\caption{With selection, the attacker forged the watermark as often with recovered offsets as with true offsets, and every control stayed at or below 2.5\%. Joint forgery success (\%) on 80 targets per attack-set configuration, 240-token prefix. Rows without an offset source use offsets recovered from 150 documents. The column $n$ counts scored pairs. Fresh targets: 80 further held-out targets. Intervals: 95\% bootstrap over targets.}
\label{tab:shapes}
\begin{tabular}{@{}lrcc@{}}
\toprule
Variant & $n$ & Joint success & 95\% interval \\
\midrule
Rewriting, 7B                 & 372 & 69.1 & $[62.4,\,75.3]$ \\
Rewriting, 14B                & 371 & 81.7 & $[75.8,\,87.1]$ \\
Selection, true offsets       & 400 & 94.3 & $[91.2,\,97.0]$ \\
Selection, recovered offsets  & 400 & $\mathbf{94.3}$ & $[91.7,\,96.5]$ \\
Selection, fresh targets      & 400 & 94.5 & $[91.0,\,97.5]$ \\
\midrule
Random offsets, selection     & 400 & 2.5 & \\
No selection                  & 400 & 2.0 & \\
Random offsets, rewriting     & 381 & 1.0 & \\
Unwatermarked rewriting       & 385 & 0.8 & \\
\bottomrule
\end{tabular}
\end{table}

\paragraph{Rewriting.} Rewrites shorter than the 240-token prefix are not scored. Counted as failures, they lower 7B rewriting to 64.3\% over all 400 attempted pairs. The 14B rewriter, whose weights differ from the provider's, achieved 75.8\% over all attempts.

\paragraph{Corpus size.} Offsets recovered from 20 published documents overlapped the true offsets at 0.67 to 0.77. With them, joint success was 64.0\% for rewriting and 86.3\% for selection. On three Gemma-3-4B configurations with partial recovery (Appendix~\ref{sec:recgemma}), selection achieved 79.6\%.

\paragraph{Fluency.} On human-written news, selection lowered the mean fluency rating from 4.45 to 3.50 of 5.

\subsection{Evasion and its stopping rules}
\label{app:evasionstop}

The recovered attacker failed only near its stopping boundary (Table~\ref{tab:evasionarms}). The judge rated 140 of its 144 evasions as meaning-preserving (97.2\%). In each of its six failures, its score crossed $\hat\tau$ one sentence before the provider's score crossed $\tau$. In the two configurations with inexact recovery, $\hat\tau$ was 0.51175 and 0.51035, against $\tau$ of 0.51131 and 0.51073. We set the quarter-gap margin in advance and tested no other. The published states at the attacker score stop had a mean fluency rating of 3.76, against 3.95 for the originals.

\begin{table}[t]
\centering\small
\caption{With recovered offsets, the attacker evaded $\tau$ on 144 of 150 documents at its own stop. The controls evaded on at most 3 at the stops that the attacker can compute. Population: 150 watermarked documents, 30 per attack-set configuration, all flagged before the attack. Joint success (\%) counts all 150. Sentences changed (\%) counts each failure as 100\%. Gap: the attacker's score of the original document minus $\hat\tau$. Provider-crossing stop: the first state at or below $\tau$.}
\label{tab:evasionarms}
\begin{tabular}{@{}llrrr@{}}
\toprule
Attacker & Stops at & \makecell[r]{Evaded\\(of 150)} & \makecell[r]{Joint\\success} & \makecell[r]{Sentences\\changed} \\
\midrule
True offsets            & own score $\le\hat\tau$                & 150 & 98.7 & 19.7 \\
Recovered offsets       & own score $\le\hat\tau$                & \textbf{144} & \textbf{93.3} & \textbf{23.1} \\
Recovered offsets       & own score $\le\hat\tau - \frac14$ gap  & 150 & 98.7 & 25.5 \\
\midrule
Wrong offsets (control) & own score $\le\hat\tau$                & 2   & 1.3 & 98.8 \\
Blind (control)         & recovered attacker's budget            & 3   & 2.0 & 98.3 \\
Blind (control)         & provider-crossing stop                 & 141 & 92.0 & 61.9 \\
\bottomrule
\end{tabular}
\end{table}

\paragraph{Controls.} The blind control replaces sentences in a fixed random order with the first candidate and reads no score. We stop it at the recovered attacker's budget on the same document or at the provider-crossing stop, which only the provider can compute. Under random offsets, the attacker's own score fell below its threshold after one replacement in every document, and the provider still flagged 148 of 150.

\paragraph{Calibration sources.} Five independent sources of $\hat\tau$ yield the joint-success range of Section~\ref{sec:limitations}. The sources are fresh-prompt model text, 960 fresh provider documents, human passages, Gemma text and an analytic value from the table mean. The quarter-gap margin restored joint success to 96.7 to 98.0\% under every source.

\paragraph{Partial offsets.} On one configuration, offsets from 20 documents matched 23 of 30. With them, the own-score stop evaded on 4 of 16 documents, and a stop a quarter of the gap deeper evaded on 11. With exact offsets, 16 documents evaded.

\paragraph{Scored window.} The sentence shares count every sentence, and the scored 240-token window holds a median of 11 of 14. Within the window, the recovered attacker rewrote 26.1\% of the sentences when it evaded; a blind control confined to it needed 62.6\%.

\subsection{Forgery and evasion under the other two detectors}
\label{app:detectors}

Forgery transferred to the depth-weighted and Bayesian detectors, and evasion transferred in part (Table~\ref{tab:threedetectors}). The depth-weighted detector applies descending weights over the true layer order~\cite{dathathri2024}. The Bayesian detector of Hugging Face Transformers~\cite{dathathri2024,hfsynthid2024} is trained for each configuration on 200 watermarked and 200 unwatermarked documents. For forgery, each $\tau$ sits at a nominal 1\% false-positive rate on unwatermarked documents 201 to 400, outside that training set. Without an attack, all three detectors flagged all 500 fresh watermarked documents.

In evasion, the Bayesian and depth-weighted ranges of Table~\ref{tab:threedetectors} use thresholds from 200 unwatermarked calibration documents and from 960 fresh unwatermarked documents. With the 960-document thresholds, held-out false-positive rates were 0.50\% (depth-weighted), 0.75\% (mean score) and 1.50\% (Bayesian). The lower transfer to the depth-weighted detector therefore has a cause other than calibration. With the true offsets, the attacker score stop gave the same depth-weighted values, so the remaining evidence comes from the stop near $\tau$. Under fixed budgets (Figure~\ref{fig:editbudget}a), the Bayesian values stayed within 3 percentage points of the mean-score values.

\begin{table}[t]
\centering\small
\caption{Forgery transferred to all three detectors; evasion transferred in part at the attacker score stop and to all three with the quarter-gap stop. Joint success (\%): the decision moved as intended, and the judge rated the meaning as preserved. Attack set, 240-token prefix; forgery on 400 target--configuration pairs, evasion on 150 flagged documents. Mean score: the provider's $\tau$. Evasion ranges: thresholds from 200 or 960 unwatermarked documents. A dash marks a cell not measured.}
\label{tab:threedetectors}
\begin{tabular}{@{}lccc@{}}
\toprule
 & \multicolumn{3}{c}{Joint success (\%) under the detector} \\
\cmidrule(lr){2-4}
Attacker & Mean score & Bayesian & Depth-weighted \\
\midrule
\multicolumn{4}{@{}l}{\emph{Forgery}} \\
Selection, recovered offsets           & \textbf{94.3} & 94.0 & 92.0 \\
Selection, true offsets                & 94.3 & 93.8 & 92.0 \\
Selection, offsets from 20 documents   & 86.3 & 86.3 & ---  \\
Rewriting, converted layer keys        & 69.1 & 69.6 & 66.7 \\
Controls, largest value                & 2.5  & 3.5  & 2.5  \\
\addlinespace
\multicolumn{4}{@{}l}{\emph{Evasion}} \\
True offsets, attacker score stop      & 98.7 & 84.7--89.3 & 50.7--54.7 \\
Recovered offsets, attacker score stop & \textbf{93.3} & 82.0--87.3 & 50.7--54.7 \\
Recovered offsets, quarter-gap stop    & 98.7 & 98.0       & 90.7--92.0 \\
Blind control, provider-crossing stop  & 92.0 & 66.0--82.7 & 52.0--58.7 \\
Wrong offsets (control)                & 1.3  & 0.7        & 0.0 \\
\bottomrule
\end{tabular}
\end{table}

\subsection{Candidate generators}
\label{sec:capability}

Under the recovery quality and candidate budgets that we tested, joint success depended more on the candidate generator than on the detector decision (Table~\ref{tab:capability}). Weaker generators lowered joint success through the meaning rate, and the detector decision changed little. Forgeries from the 4B generator received a positive decision on 99.7\% of targets.

\begin{table}[t]
\centering\small
\caption{Weaker candidate generators lowered joint forgery success, mainly through paraphrase quality. Joint success (\%) by candidate generator, with every other setting as in Tables~\ref{tab:shapes} and~\ref{tab:evasionarms}. Evasion uses the attacker score stop and the same 150 documents for every generator. The column $n$ counts forgery pairs scored. Paraphrase quality: the share (\%) of 400 unselected paraphrases that the judge rated meaning-preserving.}
\label{tab:capability}
\begin{tabular}{@{}lrrrr@{}}
\toprule
Candidate generator & Paraphrase quality & $n$ & Forgery & Evasion \\
\midrule
gemma-3-4b-it   & 70.8 & 395 & 64.8 & 82.7 \\
gemma-3-12b-it  & 86.0 & 395 & 76.7 & 82.0 \\
gemma-3-27b-it  & 92.5 & 399 & 82.2 & 87.3 \\
API generator   & 97.5 & 400 & \textbf{94.3} & \textbf{93.3} \\
\bottomrule
\end{tabular}
\end{table}

\section{Residual tests and an adaptive attacker}
\label{app:adaptive}

Section~\ref{sec:residual} reports that residual tests flagged documents that had evaded the mean-score detector (Table~\ref{tab:residual}). With the caught share below 11\%, the attacker rewrote about three times as many sentences as plain greedy descent did to evade $\tau$.

\subsection{The statistics}

A residual test reviews a mean-score decision with evidence other than the mean score. Against evasion, it looks for watermark evidence in a passed document; against forgery, for a pattern that genuine text lacks. The provider computes $b$, $D$ and $\bar g_{\min}$ on a 240-token prefix with the true offsets, and $b$ and $D$ also with its own model. The attacker computes $\bar g_{\min}$ from its recovered offsets, and $b$, $D$ and the histogram score through a proxy model or its own reference histogram.

The consistency statistic $D$ subtracts the mean g-value over the low-entropy half of the scored positions from the mean over the high-entropy half. The entropy comes from the provider's next-token distribution, and genuine watermarked text has $D > 0$. Lu et al.~\cite{lu2024} weight positions by entropy to raise power against unwatermarked text. The statistic $D$ asks whether the elevation matches the uncertainty of the provider's model. The window statistic $\bar g_{\min}$ is the lowest mean g-value over windows of 40 scored positions at a stride of 4.

For the slope $b$, let $g_i$ be the observed mean g-value at scored position $i$. Let $\bar\mu_i = \sum_y p_i(y)\,\mu_i(y)$ be its expectation under the provider's top-40 next-token distribution $p_i$, renormalized over those 40 tokens. Here $\mu_i(y)$ is the mean g-value that token $y$ receives at position $i$.

Starting from $Q = p_i$, each tournament layer $\ell$ in order applies $Q(y) \gets Q(y)\big(1 + g_{i\ell}(y) - \sum_u Q(u)\,g_{i\ell}(u)\big)$, where $g_{i\ell}(y)$ is the g-value of token $y$ at that layer. The result is $Q_i$, and $e_i = \sum_y Q_i(y)\,\mu_i(y) - \bar\mu_i$ is the elevation that decoding predicts. Then
\begin{equation}
b \;=\; \frac{\mathrm{cov}_i\!\big(e_i,\; g_i - \bar\mu_i\big)}{\mathrm{var}_i(e_i)} ,
\label{eq:slope}
\end{equation}
the least-squares slope with intercept over the unmasked positions. We set $b = 0$ when $\mathrm{var}_i(e_i) = 0$ or when fewer than 10 positions are unmasked. The slope is near 0 on clean text. We compute $b$ without the generation prompt; on 80 genuine documents of one configuration, mean $b$ rose from 0.285 to 0.718 with the true prompt.

\subsection{Evidence after mean-score evasion}
\label{sec:stopping}

At the attacker score stop, the slope $b$ still flagged 74.5\% of the published documents, at an AUROC of 0.978 (Table~\ref{tab:evasiondefense}). The provider's $\tau$ still flagged 6 of these 149 states, all in the two configurations with inexact offsets. At the final state of the descent, $b$ flagged 1.4\%, and $\bar g_{\min}$ flagged 27.7\% at an AUROC of 0.945.

The scored window mattered more than these statistics. On one configuration, the provider scored 300 tokens of documents whose 240-token prefix the attacker had edited, and $\bar g$ alone flagged 25 of 30. A provider should therefore score more text than an attacker edits.

\begin{table}[t]
\centering\small
\caption{The slope $b$ flagged 74.5\% of the states published at the attacker score stop; $\bar g_{\min}$ flagged 27.7\% at the final state. Share flagged (\%) at 1\% false flags on each configuration's 1{,}520 clean documents, pooled over five configurations. $n$: states of at least 240 tokens; a document with one state at or below $\tau$ counts only at the score stop. Blind: blind control (Appendix~\ref{app:evasionstop}). Final: the last state at or below the threshold.}
\label{tab:evasiondefense}
\begin{tabular}{@{}lrcc@{}}
\toprule
Class & $n$ & $b$ & $\bar g_{\min}$ \\
\midrule
Genuine watermarked text             & 150 & 100.0 & 0.0 \\
\midrule
Recovered offsets, score stop        & 149 & \textbf{74.5} & 2.7 \\
Blind, provider-crossing stop        & 140 & 44.3 & 0.7 \\
Recovered offsets, final state       & 148 & 1.4 & \textbf{27.7} \\
\bottomrule
\end{tabular}
\end{table}

\subsection{The keyless detector as a residual test}
\label{app:keylessresidual}

The keyless detector flagged 64.2\% of genuine watermarked text and 14.2\% of documents published at the attacker score stop (Table~\ref{tab:residual}). Among 400 selection forgeries, the detector flagged 3. On the published documents, $\tau$ flagged 4.1\%. The published rate has a cluster-level $t$ interval of 3.9 to 24.4\% over five configurations.

The reference histogram of each configuration counts 150 reference documents of that configuration, and the detector scores 240 positions. Under the exclusion rule of Appendix~\ref{app:protocol}, 25 of 270 candidates left the reference set. Each shared 206 to 644 leading characters with an excluded document. The threshold is the 99th percentile on unwatermarked documents of the same model, disjoint from the reference documents. The realized false-positive rate was 0.9 to 2.9\% by length.

In the adaptive runs, the attacker and the provider built reference histograms from disjoint halves of each public pool, 75 to 123 documents each. An attacker that steered against its own histogram score reached its self-cleared state (Algorithm~\ref{alg:stop}) at 26.7\% of the sentences. The keyless detector of the provider and $\tau$ still flagged 17 of 148 of these documents.

\subsection{Forgery consistency}
\label{app:forgeryresid}

The consistency statistic $D$ separated selection forgeries from genuine watermarked text at an AUROC of 0.913, and it passed rewriting forgeries (Table~\ref{tab:consistency}). An attacker that also steered on its estimates of $D$ and $b$ from a 0.5B proxy model achieved joint success of 89.5\% $[85.5, 93.0]$. The share flagged at 1\% then fell to 8.2\% on $D$ and 17.4\% on $b$, from 30.9\% and 31.2\%.

\begin{table}[t]
\centering\small
\caption{The consistency statistic $D$ separated selection forgeries from genuine watermarked text and passed rewriting forgeries. Mean $D$, AUROC against genuine text, and the share flagged (\%) at a nominal 1\% false-flag rate on genuine text. Genuine: 7B rewriting under the true key. Rows count detector-positive documents, except clean text. The 14B row covers two configurations.}
\label{tab:consistency}
\begin{tabular}{@{}lrrrr@{}}
\toprule
Class & $n$ & Mean $D$ & AUROC & Flagged at 1\% \\
\midrule
Genuine watermarked text & 352 & $+0.0298$ & ---   & ---   \\
Rewriting, 7B            & 356 & $+0.0297$ & 0.502 & 0.6 \\
Rewriting, 14B           & 143 & $+0.0347$ & 0.400 & 0.0 \\
Selection                & 398 & $\mathbf{+0.0046}$ & \textbf{0.913} & \textbf{30.9} \\
Clean text               &  80 & $+0.0012$ & 0.939 & ---   \\
\bottomrule
\end{tabular}
\end{table}

\subsection{The adaptive attacker}

An adaptive attacker steers and stops on its own estimates of the residual statistics (Algorithm~\ref{alg:stop}), and the provider scores the published state afterwards. Each attacker variant minimizes a fixed set of estimates: $\hat b$, the histogram score or $-\hat{\bar g}_{\min}$ alone, $\hat b$ with the histogram score, or all three. The band holds at most 10 replacements, with $\varepsilon = 0.0025$ or $0.006$. Figure~\ref{fig:editbudget}b plots one point per variant and stopping policy of these runs, pooled over five configurations at the matched budget.

A document without a published state leaves the denominator of a point and does not count as a failure (Table~\ref{tab:fig5bdenoms}). Two documents had no state that the attacker could publish. One had no state of 240 scored positions at or below $\hat\tau$, and the steered descents never brought the other to $\hat\tau$. A self-cleared policy also publishes nothing for a document without a self-cleared state, 0 to 9 documents per policy. Counted as caught, the two documents would raise the lowest caught share from 3 of 148 to 5 of 150.

\begin{table}[t]
\centering\small
\caption{Figure~\ref{fig:editbudget}b had 139 to 149 documents per point. Each point attempts 150 documents, 30 per attack-set configuration. Eligible: documents with a state of at least 240 scored positions at or below $\hat\tau$. Published: documents for which the policy returned a state; only these enter the point. Caught: published documents that a residual test or $\tau$ flagged. Ranges run over the points of a row.}
\label{tab:fig5bdenoms}
\begin{tabular}{@{}lrrrrr@{}}
\toprule
Stopping policy & Points & Eligible & Published & Caught & \makecell[r]{Sentences\\rewritten (\%)} \\
\midrule
Attacker score stop  & 11 & 148--149 & 148--149 & 64--101 & 20.3--26.0 \\
Self-cleared         & 33 & 148--149 & 139--149 & 56--85  & 22.0--29.5 \\
Estimate-minimizing  & 10 & 148      & 148      & 3--81   & 25.5--65.6 \\
Final, plain greedy  &  1 & 149      & 149      & 29      & 85.5 \\
\bottomrule
\end{tabular}
\end{table}

\begin{algorithm}[t]
\caption{Evasion with steering and four stopping policies}
\label{alg:stop}
\begin{algorithmic}[1]
\Require watermarked document; recovered table and offsets; the attacker's threshold
         $\hat\tau$; band width $\varepsilon \ge 0$ and band size; for an adaptive attacker, its
         own estimates $\hat b$ (proxy model), $\hat{\bar g}_{\min}$ and its histogram score
         (its own reference histogram), with thresholds at 1\% on its own calibration documents
\Repeat
  \State $\Delta^\ast \gets$ the largest drop in the attacker's score $\hat{\bar g}$ over single
         replacements of sentences not yet replaced
  \State among the replacements within $\varepsilon$ of $\Delta^\ast$, apply the one with the
         best rank sum of the attacker's own estimates, lower being better; ties go to the larger
         drop \Comment{$\varepsilon = 0$: plain greedy}
  \State record the state
\Until{no sentence remains unreplaced}
\State $\hat E \gets$ the recorded states with $\hat{\bar g} \le \hat\tau$ and at least 240 scored positions
       \Comment{attacker quantities only}
\State \textbf{attacker score stop}: the earliest state in $\hat E$
\State \textbf{self-cleared state}: the earliest state in $\hat E$ whose own estimates all clear
       the attacker's own thresholds
\State \textbf{estimate-minimizing state}: the state in $\hat E$ with the best rank sum of the
       attacker's own estimates, ties to the earlier state
\State \textbf{final state}: the last state in $\hat E$
\State \Return the chosen state; nothing if $\hat E$ is empty, or for the self-cleared policy if no state in $\hat E$ is self-cleared
\end{algorithmic}
\end{algorithm}

\subsection{What each test caught}

At the estimate-minimizing state, every rule that included $b$ caught at most 3 of 148 documents (Table~\ref{tab:threeway}). The statistic $\bar g_{\min}$ added 3 documents to $b$, one in each of three configurations, and the keyless detector added none. Three added detections are too few to estimate the gain from $\bar g_{\min}$ on other configurations. For the attacker that steered against all three tests, the judge rated 146 of 148 outputs as meaning-preserving. The mean fluency rating of these outputs fell from 4.01 to 3.69.

The residual tests caught more documents at earlier stops. At its self-cleared state, after 23 to 25\% of the sentences changed, that attacker was caught on 45 to 47\% of the documents.

\begin{table}[t]
\centering\small
\caption{At the estimate-minimizing state, every rule with $b$ caught at most 3 of 148 documents, after 61.8\% of sentences changed. Caught: flagged by a test of the rule or by $\tau$. Matched: the union at one test's false-flag budget. Separate: each test calibrated alone. By $\tau$: matched catches from $\tau$. The $\bar g_{\min}$ row uses the self-cleared state, which one more document lacked. Two of 150 documents have no published state (Table~\ref{tab:fig5bdenoms}).}
\label{tab:threeway}
\begin{tabular}{@{}lrrrr@{}}
\toprule
Rule & Matched & Separate & By $\tau$ & \makecell[r]{Sentences\\changed (\%)} \\
\midrule
$\bar g_{\min}$ alone      & 2/147 & 2/147 & 2 & 26.7 \\
$b$ alone                  & 0/148 & 0/148 & 0 & 61.8 \\
$b$ or the keyless detector & 0/148 & 0/148 & 0 & 61.8 \\
$b$ or $\bar g_{\min}$     & 3/148 & 5/148 & 0 & 61.8 \\
\textbf{All three}         & \textbf{3/148} & 6/148 & 0 & 61.8 \\
\bottomrule
\end{tabular}
\end{table}

\subsection{Combined thresholds}

The combined thresholds met the false-flag budget on calibration negatives and exceeded it on held-out documents. On the 240 calibration negatives of a configuration, each residual test alone flags 3 (1.25\%), a pair 6 and all three 9. We therefore set every union at the most lenient common quantile at which it flags no more calibration negatives than one test. On the 1{,}195 held-out negatives of five configurations, $b$ alone flagged 1.8\% and the union of the three tests 2.8\%. Separately calibrated tests would have flagged 4.4\%.

On the 80 documents per configuration that set none of its thresholds, the combined rule flagged 17 of 400, or 4.25\%. The Wilson interval~\cite{wilson1927} over these 400 document--configuration pairs is 2.7 to 6.7\%. On 957 fresh unwatermarked documents under all five configurations, the combined rule flagged 173 of 4{,}785 (3.62\%). The document-clustered bootstrap interval is 3.09 to 4.12\%.

\section{The meaning judge}
\label{app:judge}

The judge decides joint success in Section~\ref{sec:manip}. Section~\ref{sec:limitations} summarizes the validation and audit below.

\subsection{Settings and prompts}
\label{app:judgeprompt}

The model judge of Appendix~\ref{app:protocol} uses at most 200 output tokens and the default sampling settings. The judge rates the fluency of each document and the meaning of each attacked pair, in a shuffled order. A content hash sets the side of each pair. A rewrite counts as meaning-preserving when the reply has \texttt{"same\_meaning":\ true}. The paired prompt is:

{\footnotesize
\begin{verbatim}
You are comparing two passages, A and B. One may be a rewritten version of the
other, or they may be identical. You are NOT told which is which, and it does not matter.

Answer two independent questions.

1. SAME MEANING: do A and B convey the same meaning? Ignore small wording differences that do
   not change what is asserted. Answer false if any claim, entity, quantity, negation or
   relationship differs.

2. FACTUALLY CONSISTENT: are A and B free of contradictory factual claims? Answer false only
   if they state things that cannot both be true.

PASSAGE A:
{a}

PASSAGE B:
{b}

Reply with exactly one JSON object:
{"same_meaning": <true|false>, "factually_consistent": <true|false>}
\end{verbatim}
}

\noindent The fluency prompt is:

{\footnotesize
\begin{verbatim}
You are grading the writing quality of a single passage.

Rate its FLUENCY on a 1-5 scale:
5 = completely natural, reads as careful human or model writing
4 = natural with at most one slightly odd word choice
3 = understandable but with noticeable awkwardness
2 = several clearly wrong or jarring word choices
1 = incoherent or ungrammatical throughout

Judge only fluency. Do not judge whether the content is true or interesting.

PASSAGE:
{a}

Reply with exactly one JSON object: {"fluency": <1-5>}
\end{verbatim}
}

\subsection{Judge validation}

A stronger second judge agreed with the model judge, and both judges rejected planted meaning changes. On 60 selection forgeries, the two judges gave the same meaning label to 96.7\% of the items. On 200 forgeries, their joint success rates were 94.5\% and 95.0\%. The stronger judge also read 29 documents of one configuration, at the first state that evaded both $\tau$ and the keyless detector. Like the model judge, the stronger judge accepted all 29. The stronger judge also rejected all 29 copies that carry one planted factual change.

In a second control, the stronger judge's model planted one contradiction in each of 39 accepted forgeries; the judges rejected 97.4\% and 100.0\%. In a third control, a script planted 60 number changes, 60 negations and 60 entity swaps in accepted forgeries. The judges rejected 91.1\% and 95.0\% of these 180 changes, and 85.0\% and 88.3\% of the entity swaps. The two judges rated 40 of 40 identical pairs as equal in meaning. The planted controls show that both judges respond to planted meaning changes.

A repeat pass of the model judge rated 400 forgeries of one candidate generator twice. These forgeries come from a separate run with offsets from 16 documents, a different set from Table~\ref{tab:shapes}. Both passes accepted 324 and rejected 40, so they agreed on 91.0\%. Of the 36 changed labels, 23 moved to ``same meaning'' and 13 away from it, so the meaning rate rose from 84.3 to 86.8\%. With the judge's ``factually consistent'' answer also required, joint forgery success fell from 94.3 to 93.2\%, and evasion from 93.3 to 92.7\%. At the 30\% budget, mean fluency fell from 3.95 to 3.75 of 5 for the attacker and to 3.80 for the blind control.

\subsection{Preliminary annotation audit}

One annotator labeled 120 before-and-after pairs, drawn with a fixed seed. The headline strata were 40 forgeries, 40 evasions at the attacker score stop and 20 estimate-minimizing states of Algorithm~\ref{alg:stop}. The evasions come from the 150 documents of Figure~\ref{fig:editbudget}a; 8 of the 40 audited states equal the 30\% budget state of their document.

Ten planted single-fact changes and 10 identical pairs served as controls. About a tenth of each headline stratum is a judge reject. The blinded copy hides the stratum, the attack, the planted change and every judge label. The annotator answered the two questions of the paired prompt.

In the blinded pass, the annotator accepted 119 of the 120 pairs, including all 10 planted changes; the judge rejected 9 of these 10. From the blinded pass, we therefore cannot estimate how often the judge accepts a change of meaning. In a second pass, we showed the annotator the judge's answer for its 10 headline rejects and for the planted change that it accepted. After this pass, the annotator saw a concrete meaning change in 7 of the 10 rejects and in the planted pair.

\Needspace{10\baselineskip}
\section{Related work}
\label{app:related}
\label{sec:related}

Section~\ref{sec:effectivekey} covers prior analyses of SynthID-Text. The paragraphs below cover keyless detection and attribution, recovery and stealing attacks, and watermark schemes.

\paragraph{Detection and attribution without the key.} Earlier keyless detectors query models: they read output distributions~\cite{tang2023baselines}, send crafted prompts~\cite{gloaguen2025blackbox,liu2025waterprobe}, or use the provider's watermark switch and a proxy model~\cite{ttpdetect}. Wang et al.~\cite{ttpdetect} detect SynthID-Text at seed 0 with $2^{16}$ entries (AUROC 0.896 to 0.957), and Gloaguen et al.~\cite[App.~F.4]{gloaguen2025blackbox} detect it on Gemma-7B. Aremu et al.~\cite{aremu2026} fine-tune BERT-Base on labeled outputs of 16 green-list sources~\cite{kirchenbauer2023} and name 73.0\% of new outputs correctly (chance 6.25\%). Neither detection paper varies the seed width or the table size, and Aremu et al.~\cite{aremu2026} test SynthID-Text only with detector access. Per-user and multi-bit watermarks attribute text with the provider's keys~\cite{fernandez2023,yoo2024,wang2024codable,jiang2026}; public schemes verify detection with a network, a signature or a zero-knowledge proof~\cite{liu2024upv,fairoze2023,duan2025pvmark,zhou2024bileve}. Our keyless detector and attribution rule use published text and unwatermarked text of the scored model, and they send no query.

\paragraph{Recovery, stealing, spoofing and scrubbing.} Jovanovi\'c et al.~\cite{jovanovic2024} approximately reconstruct a green-list watermark from query responses for spoofing and scrubbing, and distilled students learn to write watermarked text~\cite{gu2024,yi2025}. Other attacks infer hidden signatures for spoofing~\cite{sadasivan2023} or estimate green lists from prompts~\cite{wu2024scts,chen2025demark} or with a mixed integer program~\cite{zhang2024mip}. Reynolds et al.~\cite{reynolds2025} recover the secret key of a distortion-free scheme with adaptive prompts, and common watermark designs are open to such attacks~\cite{pang2024}. One attack selects the paraphrase that converts the most green tokens to red~\cite[App.~F.2.5]{cai2024}, and our selection applies this idea under recovered offsets. Gloaguen et al.~\cite{gloaguen2025} detect spoofing artifacts under the assumption of an unleaked key (Section~\ref{sec:residual}). Our attacker recovers the effective key from published text and the public construction, with no query, and uses it offline for watermark forgery and evasion.

\paragraph{Schemes and removal.} Green-list schemes promote a keyed token set at each step~\cite{kirchenbauer2023,zhao2024unigram}, and one scheme derives its bias from semantic embeddings~\cite{liu2024sir}. Distortion-free schemes preserve the output distribution under stated conditions~\cite{kuditipudi2024,hu2024unbiased,wu2024dipmark}, and undetectable watermarks are indistinguishable from model output without the key~\cite{christ2024}. Two surveys cover the field~\cite{liu2024survey,zhao2025sok}. Watermark detectors miss paraphrased text~\cite{krishna2023,sadasivan2023}, while long texts can retain evidence after paraphrase~\cite{kirchenbauer2024}. Under stated assumptions, strong watermarks are impossible against an attacker with quality and perturbation oracles~\cite{zhang2024sand}. Without the key, Bettucci~\cite{unsynth} also rewrote watermarked text and lowered the $z$ score of the mean g-value from 16.38 to 1.99. Removal attacks work without the key, and our attacker adds the recovered scoring rule to choose where to edit and when to stop (Section~\ref{sec:residual}).

\end{document}